\documentclass[11pt]{article}

\usepackage[margin=1in]{geometry}
\usepackage[T1]{fontenc}
\usepackage{lmodern}
\usepackage{amsmath,amssymb,amsthm}
\usepackage{booktabs}
\usepackage{graphicx}
\usepackage{xcolor}
\usepackage{longtable}
\usepackage{array}
\usepackage[numbers,sort&compress]{natbib}
\usepackage[hidelinks]{hyperref}
\usepackage{url}
\usepackage{xurl}

\newtheorem{definition}{Definition}
\newtheorem{proposition}{Proposition}

\newcommand{\HNFL}{\textsc{hnfl}}
\newcommand{\HNDL}{\textsc{hndl}}

\newcommand{\Xeff}{\tilde{X}}

\title{Harvest-Now, Forge-Later:\\
Classical Trust Ends at Removal, Not Adoption}

\author{Konstantinos Karagiannis\thanks{Senior Director, Quantum Computing Services, Protiviti. Email: \texttt{konstantinos.karagiannis@protiviti.com}.}}

\date{December 7, 2026}

\begin{document}
\maketitle

\begin{abstract}\sloppy
Harvest-Now, Decrypt-Later has an integrity counterpart, Harvest-Now, Forge-Later (HNFL): once a cryptographically relevant quantum computer (CRQC) exists, an adversary forges signatures under classical trust anchors that verifiers still accept. We argue that post-quantum signature migration should be measured by removal of classical anchors, not adoption of new ones, and that the classical anchors most exposed to a first CRQC are boot-level firmware roots, not TLS roots. We test both claims with a pilot census of 30 public trust anchors and signing keys in five classes and published data on past transitions. Adoption is fast: new roots reached every major trust store in about three years, and 91\% of signaling DNS resolvers trusted a new root key within two months. Removal is not: a Let's Encrypt cross-sign expired 9.3 years after its successor root was created, 0.5--3.5\% of signaling resolvers still report a root key revoked 7.5 years ago, and an out-of-support Surface Laptop we examined trusts its 2023 and expired 2011 boot CAs but lacks the new key-exchange key. Ranked by weight times years of exposure, six Microsoft Secure Boot keys, all RSA-2048 and serving overlapping PC populations, share the highest score. TLS roots draw level only among clients that cannot update and stay in service 13 years or more. A CRQC before late 2029 would find at least 27 of the 30 anchors exposed. Assuming baseline device lives, retained keys and still-shipping devices that never verify post-quantum signatures, all 14 firmware anchors remain exposed at six years (November 2032), and 13 at eight years under a three-year shipment window (7 with none), while all 13 root-store, code-signing and timestamping anchors are uncertain, reflecting the gap between adoption and removal. A signature Mosca gap fails every code-signing and timestamping anchor at six years, even where verifiers retire it in time.
\end{abstract}

\section{Introduction}

Discussion of the quantum threat to public-key cryptography has centered on confidentiality. Under Harvest-Now, Decrypt-Later (\HNDL), traffic recorded today is decrypted once a cryptographically relevant quantum computer (CRQC) exists, and Mosca's inequality~\cite{mosca2018} gives a planning rule: if the secrecy lifetime of the data plus the migration time exceeds the time to a CRQC, the data is already at risk. Signatures fail differently. A signature produced before the CRQC exists is not made unsafe by the machine; what becomes unsafe is every verifier that still accepts the classical key after the machine exists, because the adversary can then produce new signatures that verify. The asset at risk is not a ciphertext but a trust relationship.

We call the adversary strategy Harvest-Now, Forge-Later (\HNFL).\footnote{The author used the term publicly in a podcast episode released on 4 December 2025~\cite{karagiannis_pqshield}. Entrust used it in August 2026 for long-lived signed assets~\cite{entrust2026}. We claim use of the term, not coinage.} What is ``harvested'' is mostly the trust map, meaning which verifier populations will accept which anchors, and for how long. The quantity of interest is therefore the acceptance lifetime of a verification key, not the secrecy lifetime of data, and it depends on properties of verifiers that certificate fields do not record. Section~\ref{sec:hnfl} explains how this relates to the closely related notion of Trust-Now, Forge-Later.

The central difficulty is empirical. Whether a trust anchor is exposed depends on how long its verifiers will accept it, how long migration takes, and how many verifiers never update, and none of these is recorded anywhere. A recent systematic review of Mosca-style timing models names empirical evidence on migration duration as an open gap~\cite{baradziej2026}.

This paper makes two claims that run against how post-quantum migration is usually discussed, and tests them against measurements. First, migration progress should be measured by \emph{removal} of classical anchors, not \emph{adoption} of post-quantum ones: a migration is complete not when the replacement is trusted, but when the predecessor no longer is. Exposure ends only when the last verifier stops accepting the classical key, and in every past transition we could measure, removal lagged adoption by years or never finished. Second, early CRQC capacity will be scarce, and the keys that offer an adversary the widest and longest exposure are firmware and platform roots, not the TLS roots that dominate discussion. Exposure is not the same as attacker utility, which also depends on what a forgery requires and what using it reveals. The census supports the first claim directly and the second in a narrower form, stated in Section~\ref{sec:attack}. The contributions are:
\begin{enumerate}
\item A comparison of adoption and removal across six classical transitions, and the removal-complete fraction as a progress measure for signature migration (Sections~\ref{sec:addremove} and~\ref{sec:removal}).
\item An exposure-weighted ranking of target priority for the census anchors, weighting each by its verifier population and years of exposure and ordering keys by how soon a CRQC could break them, with a like-for-like comparison of the verifier populations that can and cannot update (Sections~\ref{sec:attackdef} and~\ref{sec:attack}).
\item A reproducible pilot census of 30 public trust anchors and signing keys in five strata, with a public coding protocol, a coding sheet with per-anchor rationales and sources, a validator, and analysis code, including a worked Secure Boot case showing that certificate expiry is not the trust horizon (Sections~\ref{sec:census} and~\ref{sec:expiry}).
\item Migration times measured from key rollovers and from the SHA-1 to SHA-2 algorithm migration, and measured sizes of the verifier populations that did not update after a transition (Sections~\ref{sec:ymeasured} and~\ref{sec:residual}).
\item An exposure model that separates the acceptance window of an anchor from the signature Mosca gap of its last classically signed artifact, and shows that the two disagree for code-signing and timestamping anchors (Sections~\ref{sec:model} and~\ref{sec:mosca}). The gap formula itself is not new: it matches term for term the authentication margin of Alam~\cite{alam2026}. What is new here is the separation from the acceptance window and its per-anchor application.
\item A statement of the condition under which the deadlines of Executive Order 14412~\cite{eo14412} imply that signature migration must start before key-establishment migration, evaluated with the measured migration ranges (Section~\ref{sec:policy}).
\end{enumerate}
We report throughout where the results depend on coding choices, and test the choices that matter most.

\section{Background and related work}
\label{sec:related}

\paragraph{Mosca's inequality and its extensions.} Mosca~\cite{mosca2018} frames quantum risk as $X+Y>Z$, with $X$ the security shelf life of protected information, $Y$ the migration time, and $Z$ the time until a CRQC. The inequality was formulated for confidentiality. Alam extends it to authentication with a margin $H_A=L_A+M_A-Q$ (authentication lifetime plus migration time minus time to a quantum threat) in a risk framework for wide-area networks~\cite{alam2026}; this is the same expression as the signature Mosca gap of Section~\ref{sec:mosca}. Baradziej reviews Mosca-style models after the 2025--2026 reductions in resource estimates and identifies the lack of measured migration durations as a gap~\cite{baradziej2026}. The annual expert surveys of Mosca and Piani give a distribution for $Z$~\cite{moscapiani2025}; we use it only to interpret fixed horizons (Section~\ref{sec:robust}).

\paragraph{Resource estimates.} Shor's algorithm~\cite{shor1997} breaks RSA and elliptic-curve signatures given a sufficiently large fault-tolerant machine. Resource estimates have fallen steeply. Gidney~\cite{gidney2025} estimates that 2048-bit RSA could be factored in under a week with fewer than a million noisy qubits, and a 2026 Google Quantum AI whitepaper gives lower estimates for 256-bit elliptic-curve discrete logarithms~\cite{google2026ecc}. Google has set 2029 as the date for its own post-quantum migration and gives authentication priority~\cite{google2026pqc}, and Aaronson reports that hardware and error-correction experts he trusts expect a fault-tolerant machine able to break deployed cryptosystems by around 2029~\cite{aaronson2026}. A single $Z$ is therefore a simplification: elliptic-curve anchors may fall earlier than RSA-2048, and RSA-4096 later. We take $Z$ as an uncertain input, report exposure as a function of it, and test an earlier break for elliptic-curve anchors.

\paragraph{Signature-side risk.} Ivezic has described the signature-side risk since 2018 as ``Sign Today, Forge Tomorrow'', later ``Trust Now, Forge Later'', with emphasis on roots of trust fixed at manufacture~\cite{ivezic_stft}. Ounsworth proposed ``Trust-Now-Forge-Later'' on the NIST pqc-forum in July 2025 for roots that are set at manufacture and cannot be updated in the field~\cite{ounsworth2025}. Ivezic has also argued that signature migration should come before or alongside encryption migration because trust infrastructure takes longest to change~\cite{ivezic_sigfirst}. This work establishes the risk and the sequencing argument qualitatively. The present paper measures public anchors against an explicit model and states the sequencing argument as a condition on migration times.

\paragraph{Standards and policy.} NIST has standardized ML-DSA and SLH-DSA~\cite{fips204,fips205} and approved the stateful hash-based schemes LMS and XMSS~\cite{sp800208}; its final transition report deprecates quantum-vulnerable public-key algorithms after 2030 and disallows them after 2035~\cite{nistir8547}. Because of the harvest-now, decrypt-later threat, NIST's guidance places key establishment first~\cite{nistir8547}. CNSA~2.0 sets separate timelines for software and firmware signing~\cite{cnsa2}. Executive Order 14412 requires federal high-value assets and high-impact systems to use post-quantum key establishment by 31 December 2030 and post-quantum signatures by 31 December 2031~\cite{eo14412,cloudflare2026eo}, and OMB Memorandum M-26-15 sets out how agencies execute it~\cite{omb_m2615}.

\paragraph{Removal of classical trust.} That post-quantum authentication protects nothing while classical credentials are still accepted is established for TLS. Chromium's post-quantum authentication roadmap states that adding post-quantum options without removing classical ones gives no security benefit, and makes a required post-quantum PKI a later stage~\cite{chromium_pqauth2026}. IETF drafts on signature migration and on downgrade protection for TLS servers start from the same observation~\cite{reddy_pqsigmig,sheffer_pqcontinuity}, and the summary of the IAB workshop on post-quantum authentication held in Prague in October 2026 makes it the definition of done: ``a migration is not finished until verifiers stop accepting classical roots,'' however many post-quantum certificates are in place, and cross-signing a post-quantum root from a classical one leaves trust dependent on the retiring algorithm~\cite{iab_prague2026}. Browser root programs have also begun to schedule removal by key age: Mozilla removes the websites trust bit when a root's key material is 15 years old, and Chrome applies the same limit~\cite{mozilla_mrsp29,mozilla_rootlifecycle,sectigo_rootlifecycle}. We take the principle from this work. What this paper adds is a measurement of how long removal has taken, and of how many verifiers it never reached, across trust-anchor classes beyond TLS.

\paragraph{Broken signature primitives.} MD5 is the one signature primitive whose break was used against a trust hierarchy. A rogue CA certificate built from an MD5 chosen-prefix collision was demonstrated in 2008~\cite{stevens2009}, and the Flame malware, found in 2012, carried a code-signing certificate forged with a new variant of that attack and used it to pose as Windows Update~\cite{fillinger2015}. Sections~\ref{sec:removal} and~\ref{sec:attack} return to this case.

\paragraph{Post-quantum authentication.} Sikeridis, Kampanakis and Devetsikiotis measured the cost of post-quantum certificates in TLS~1.3~\cite{sikeridis2020}, and Kampanakis and Sikeridis proposed hash-based signature parameters for software signing and secure boot~\cite{kampanakis2019}. D'Onghia and Lioy survey how secure boot, measured boot and remote attestation can move to post-quantum signatures~\cite{donghia2025}. That work addresses how to deploy post-quantum signatures; this paper addresses which classical anchors remain exposed while that deployment proceeds.

\paragraph{Long-term signatures, timestamps and transparency logs.} Proving that a signed artifact existed before some date is an old problem. Linked hash-based timestamping~\cite{haber1991}, renewable evidence records~\cite{rfc4998}, and blockchain-anchored timestamps~\cite{opentimestamps} can provide existence proofs whose integrity rests on hash functions rather than on a classical signature. RFC~3161 timestamp tokens~\cite{rfc3161} cannot, because the token is itself a classical signature. LINCOS combines timestamp chains with information-theoretic techniques for long-term integrity and confidentiality~\cite{lincos2017}. Transparency logs are a widely deployed candidate: Certificate Transparency~\cite{rfc6962} and Sigstore's transparency log~\cite{sigstore2022} record artifacts in append-only Merkle trees, so an inclusion proof is a hash computation. The tree heads that commit to those trees are, however, signed with classical keys. An inclusion proof therefore establishes prior existence against a quantum adversary only if the tree head itself was fixed before the CRQC existed by evidence that does not rest on a classical signature, for example by publication into a hash-linked archive. Browsers that enforce Certificate Transparency also do not check inclusion proofs: they check signed certificate timestamps, which are classical signatures by the logs~\cite{rfc6962}, so a CRQC that can forge a log's key can produce them too, and an archived tree head protects only a verifier that checks inclusion against it. These mechanisms bear directly on the evidence-requirement term $\tau_a$ of our model: the question for a census is not whether such mechanisms exist but whether the verifiers of a given anchor require them.

\section{HNFL: definition and threat model}
\label{sec:hnfl}

\begin{definition}[Harvest-Now, Forge-Later]
HNFL is an adversary strategy against signature trust. Before a cryptographically relevant quantum computer exists, the adversary identifies classical verification keys that verifiers will still accept once it does, and collects any that are not public. Once it exists, the adversary forges signatures under those keys. Unlike the harvest in HNDL, the preparation is an advantage, not a requirement: most of the material stays obtainable afterwards. HNFL targets integrity and authenticity, and its exposure is measured by the acceptance lifetime of a verification key, not by the secrecy lifetime of data.
\end{definition}

The definition is verifier-centric. A signature is valuable to an adversary only because some verifier will accept it, so the unit of exposure is an anchor--verifier relationship rather than a key or a ciphertext.

\paragraph{Adversary.} The adversary (i) can record public keys, certificates, trust-store membership and signed artifacts before the CRQC exists; (ii) breaks no cryptography before then; (iii) afterwards recovers classical private keys or otherwise forges signatures; and (iv) targets verifiers that still accept the classical anchor. No interception of secret traffic is required.

\paragraph{Relation to Trust-Now, Forge-Later.} Trust-Now, Forge-Later~\cite{ivezic_stft,ounsworth2025} names the same phenomenon from the defender's side: trust placed in a classical key today can be abused later. \HNFL{} names it from the adversary's side, as \HNDL{} does for confidentiality. The parallel with \HNDL{} is not exact. There the harvest is necessary, because traffic that was not recorded cannot be decrypted later. Here most public keys and certificates are published, and nothing in the exposure model of Section~\ref{sec:model} depends on collecting them early. The preparation matters in two cases. For anchors whose keys are not published (Appendix~\ref{sec:obs}), the key must be extracted from a device or firmware image while such devices and images are obtainable. And the trust map itself, meaning which populations accept which anchors and for how long, must be learned before it can be exploited. We use \HNFL{} for the strategy and its exposure measure, and we do not redefine Trust-Now, Forge-Later.

\paragraph{Out of scope.} HNFL is distinct from \HNDL, from implementation and side-channel attacks, and from resource estimation for Shor's algorithm. We do not predict $Z$.

\section{Exposure model}
\label{sec:model}

\subsection{Anchors and variables}

An anchor is a tuple $a=(pk_a,\pi_a,\mathcal{P}_a,\mu_a)$ of a verification key, a trust policy, a verifier population, and an update mechanism. Let $\mathcal{A}$ be the anchors in scope and $w_a\ge0$ the ordinal verifier weight of $a$ (Section~\ref{sec:census}). The exposed-anchor fraction $F$ uses the normalized weights $\tilde{w}_a=w_a/\sum_{b\in\mathcal{A}}w_b$; the target priority $V_a$ uses $w_a$ directly. Neither corrects for overlap, since one device can trust several anchors. All times are in years from the census date (10 November 2026). Table~\ref{tab:vars} lists the variables.

\begin{table}[htbp]
\centering
\small
\begin{tabular}{@{}l p{0.78\linewidth}@{}}
\toprule
Symbol & Meaning \\
\midrule
$Z$ & Time from the census date to a CRQC (a scenario input, not an estimate). \\
$X_a$ & Effective trust horizon: time until the last verifier in the coded population stops accepting $a$, including trust-store removal lag. Not the certificate \texttt{notAfter}. For $u_a=0$ the coded population is the installed base without an update path; for $u_a=1$ it is the population that can update, and verifiers that cannot are treated separately (Section~\ref{sec:robust}). \\
$R_a$, $D_a$ & For anchors still shipping in new devices at the census date: the remaining shipment window and the device life after last shipment, so that $X_a=R_a+D_a$. \\
$Y_a$ & Migration time: time to replace $a$ across $\mathcal{P}_a$ (inventory, procurement, firmware, certification, deployment, re-signing). Coded as a range $[Y_a^-,Y_a^+]$ from measured rollovers (Section~\ref{sec:ymeasured}); Section~\ref{sec:addremove} separates the adoption, signing and removal times it stands for. \\
$u_a$ & Field-update feasibility: $1$ if $a$ can be replaced in the field, $0$ if fixed at manufacture or without an update path for the coded population. If $u_a=0$, $Y_a=\infty$. \\
$\tau_a$ & Evidence requirement: share of $a$'s verifiers that accept a classical signature under $a$ only together with evidence, unforgeable after the CRQC exists, that the signed artifact existed before it. It gates $W_a$ rather than scaling it (Section~\ref{sec:expwindow}). \\
$L_a$ & Required verification lifetime of the last classically signed artifact under $a$, counted from when it is signed. Coded as a range $[L_a^-,L_a^+]$ from the class of artifact $a$ signs directly. \\
\bottomrule
\end{tabular}
\caption{Model variables.}
\label{tab:vars}
\end{table}

\subsection{Exposure window}
\label{sec:expwindow}

A field-updatable anchor is retired when migration completes, so its acceptance ends at whichever comes first, the trust horizon or the end of migration. Define the effective horizon
\begin{equation}
\Xeff_a=\begin{cases} X_a & u_a=0,\\ \min(X_a,Y_a) & u_a=1,\end{cases}
\end{equation}
and the exposure window
\begin{equation}
W_a(Z)=\mathbf{1}[\tau_a<1]\,\max\bigl(0,\;\Xeff_a-Z\bigr).
\label{eq:w}
\end{equation}
Evaluating~\eqref{eq:w} at $Y_a^-$ and $Y_a^+$ gives a band $[W_a^-,W_a^+]$. An anchor is \emph{definitely exposed} at $Z$ if $W_a^->0$, \emph{clear} if $W_a^+=0$, and \emph{uncertain} otherwise. For comparison we also report the unmitigated acceptance window $W^\circ_a(Z)=\mathbf{1}[\tau_a<1]\max(0,X_a-Z)$, which ignores migration. $W_a$ is the \emph{maximum residual exposure window}, a duration to the last exposed verifier, so the evidence requirement enters as a gate: if any verifier accepts a classical signature without post-quantum evidence ($\tau_a<1$), that verifier stays exposed for the whole window, and the share of verifiers that demand evidence belongs in the population-level measure below, not in the duration.

\begin{proposition}
If $u_a=0$, then $W_a(Z)>0$ iff $X_a>Z$ and $\tau_a<1$. If $u_a=1$, then $W_a(Z)>0$ iff $X_a>Z$, $Y_a>Z$, and $\tau_a<1$.
\end{proposition}
\noindent The proof is immediate from~\eqref{eq:w}. For a non-updatable anchor, migration time is irrelevant and only the trust horizon and the evidence requirement matter.

A classical timestamp authority does not raise $\tau_a$: its own signature is forgeable after the CRQC exists, so it cannot prove prior existence against a quantum adversary. Only evidence whose integrity is post-quantum (a post-quantum signature, or a hash-linked record fixed before the CRQC exists) counts.

$\tau_a$ describes verifiers, not artifacts. Post-quantum evidence that legitimate artifacts existed before the break does not by itself stop a forgery: an attacker who can sign under a classical key that is still trusted produces a new artifact, and only a verifier that demands such evidence rejects it. How many legitimate artifacts carry the evidence decides something else, namely whether they stay verifiable once verifiers start demanding it, which is the question of the signature Mosca gap (Section~\ref{sec:gapdef}). Removal of classical trust and preservation of historical artifacts are therefore separate migration requirements.

\subsection{Aggregate measures}

The weighted exposed-anchor fraction is
\begin{equation}
F(Z)=\sum_{a\in\mathcal{A}} \tilde{w}_a\,\mathbf{1}\!\left[W_a(Z)>0\right],
\end{equation}
reported as a band, with the unweighted fraction (all $\tilde{w}_a$ equal) alongside it. It is a share of sampled anchors weighted by ordinal verifier weight, not a share of devices: anchors overlap in the devices that trust them, and the weights are ordinal. The lower bound treats uncertain anchors as clear and the upper bound as exposed; bands are not confidence intervals.

$W_a$ bounds how long exposure lasts; it does not measure how much of a population is exposed. $X_a$ runs to the last verifier that accepts the anchor, so for an anchor that 99\% of its verifiers drop within three years and 1\% keep for ten more, $W_a$ is set by the 1\%. The population-level quantity, the \emph{population-weighted exposure}, is
\begin{equation}
\overline{W}_a(Z)=\int_Z^{\infty} \bigl(1-\tau_a(t)\bigr)\,S_a(t)\,dt,
\end{equation}
where $S_a(t)=1-r_a(t)$ is the share of $a$'s verifiers that still accept it at time $t$ (Section~\ref{sec:addremove}) and $1-\tau_a(t)$ the share of those that do so without demanding post-quantum evidence. It needs a survival curve for each anchor, which no operator publishes; Section~\ref{sec:residual} collects the two-point readings that exist. We report $W_a$ as the conservative bound.

\subsection{Adoption and removal}
\label{sec:addremove}

A migration has three clocks. The adoption time $Y^{\mathrm{add}}_a$ is the time until $a$'s verifiers trust a successor; the signing time $Y^{\mathrm{sign}}_a$ the time until nothing new is signed under $a$; and the removal time $Y^{\mathrm{rem}}_a$ the time until verifiers no longer accept $a$. In practice $Y^{\mathrm{add}}_a\le Y^{\mathrm{sign}}_a\le Y^{\mathrm{rem}}_a$. Exposure ends at removal, so the $Y_a$ in~\eqref{eq:w} is $Y^{\mathrm{rem}}_a$; the last classical artifact is produced at $Y^{\mathrm{sign}}_a$, so the $Y_a$ in the signature Mosca gap (Section~\ref{sec:gapdef}) is $Y^{\mathrm{sign}}_a$. Post-quantum versions of these times cannot yet be observed. The coded range is a migration scenario informed by classical transitions (Section~\ref{sec:ymeasured}): its lower end ($Y_a^-$) dates the adoption of a successor and its upper end ($Y_a^+$) the expiry of a cross-signed certificate, a stage-2 event (Section~\ref{sec:removal}). It approximates $Y^{\mathrm{sign}}_a$ and is a lower bound on $Y^{\mathrm{rem}}_a$, but neither end is a measured last signature or last acceptance; the date the last verifier stopped accepting the predecessor is unknown. Using it in~\eqref{eq:w} therefore understates how long field-updatable anchors stay exposed; it does not overstate it. Migration is usually tracked by adoption, as the share of connections, certificates or devices using the new algorithm. For \HNFL{} the relevant progress measure is the \emph{removal-complete fraction} $r_a(t)$, the share of $a$'s verifiers that no longer accept $a$ at time $t$; the exposed share of its verifiers at $Z$ is $1-r_a(Z)$. Section~\ref{sec:removal} shows that past transitions reached high adoption quickly while $r_a(t)$ stalled below one.

\subsection{Target priority}
\label{sec:attackdef}

Early CRQC capacity will be scarce: current estimates put a single RSA-2048 factorization at under a week of machine time~\cite{gidney2025}. An adversary must therefore choose which keys to break first. We rank anchors by an exposure-weighted target priority
\begin{equation}
V_a(Z)=w_a\,W_a(Z),
\end{equation}
the verifier weight of the anchor times the years of exposure after the break, reported as a band from $W^-_a$ and $W^+_a$, together with a cost tier from the key algorithm: tier 1 for RSA-2048 and P-256, which published estimates place within reach of the first machines~\cite{gidney2025,google2026ecc}; tier 2 for P-384 and RSA-3072, whose cost relative to RSA-2048 published estimates do not settle; tier 3 for RSA-4096 and larger keys. Tiers are assigned to the anchor's own key; Section~\ref{sec:attack} discusses the cheaper keys below it in the same chain. Because $w_a$ is ordinal, $V_a$ ranks anchors; it does not count affected verifiers. $V_a$ measures reach and duration only, so it is a proxy for what an attacker gains, not a measure of it. It leaves out what a forgery requires of the attacker besides the key, and whether using it reveals the capability; Section~\ref{sec:attack} takes these up.

\subsection{The signature Mosca gap}
\label{sec:gapdef}

Mosca's inequality transfers to signatures through the last classically signed artifact. That artifact is produced when migration completes, at time $Y_a$, and must keep verifying for $L_a$ years. Define the signature Mosca gap
\begin{equation}
G_a=L_a+Y_a-Z.
\end{equation}
This is the authentication margin $H_A$ of Alam~\cite{alam2026}. Here $Y_a$ is the signing time $Y^{\mathrm{sign}}_a$ of Section~\ref{sec:addremove}. If $G_a>0$, the last classical artifact is still required to verify after the CRQC exists. Its verifiers then face a choice: keep accepting the anchor past $Z$, which exposes them, or stop accepting it and break artifacts that are still needed. Post-quantum evidence of prior existence is the way out of that choice for the artifacts that carry it. Equivalently, define the shelf-life budget $L^*_a=Z-Y_a$: the last classical artifact is safe only if $L_a\le L^*_a$. Evaluated over the coded ranges, an anchor fails the gap if $L_a^-+Y_a^--Z>0$, passes if $L_a^++Y_a^+-Z\le0$, and is uncertain otherwise. For $u_a=0$ the coded $Y_a=\infty$ is a removal time. $G_a$ needs the signing time, which can come much earlier (nothing new is signed under the 2011 Secure Boot CAs, while devices still trust them), and a shelf life; neither is coded for these rows, so $G_a$ is not evaluated for them.

$G_a$ and $W_a$ answer different questions. An anchor can be clear on $W_a$ (its verifiers retire it in time) and still fail on $G_a$, because the artifacts signed just before retirement must outlive the break. The trust horizon $X_a$ is measured from the census date and is not a substitute for $L_a$; using it as one counts migration time twice. Table~\ref{tab:twobytwo} sets the two conditions side by side.

\begin{table}[htbp]
\centering
\small
\begin{tabular}{@{}>{\raggedright\arraybackslash}p{0.27\linewidth} >{\raggedright\arraybackslash}p{0.30\linewidth} >{\raggedright\arraybackslash}p{0.35\linewidth}@{}}
\toprule
 & Artifacts need not outlive the break ($G_a\le0$) & Artifacts must outlive the break ($G_a>0$) \\
\midrule
Anchor retired before the break ($W_a=0$) & No exposure & Old artifacts stop verifying, or need post-quantum proof that they existed before the break \\
Anchor still trusted after the break ($W_a>0$) & Live forgery & Live forgery, and no way to tell old artifacts from forged ones \\
\bottomrule
\end{tabular}
\caption{The two failure conditions of the model. $W_a$ concerns the anchor, $G_a$ the artifacts signed under it.}
\label{tab:twobytwo}
\end{table}

\subsection{Latest start dates}

If a migration must finish by a deadline $T$, the latest start is $t^{\mathrm{start}}_a=T-Y_a$. For $u_a=0$ there is no finite start date: no migration program can close the window, and the remedies are hardware replacement, post-quantum timestamping, or revocation.

\section{Pilot census design}
\label{sec:census}

\subsection{Sample}

The pilot frame has 30 anchors in five strata (Table~\ref{tab:sample}), sampled purposively and weighted toward UEFI/firmware, which is the strongest test of the mechanism. It is not a prevalence sample, and we report results by stratum rather than as a pooled prevalence. Inclusion required that an anchor be a public verification key or trust anchor, active at the census date, tied to an identifiable verifier population, and documented by at least one public source. Anchors known to exist but whose keys could not be verified publicly were included and labeled \emph{opaque} rather than dropped. A generic ``tier-1 server BMC'' row in an earlier frame was removed because it could not be tied to a named vendor. The Windows UEFI CA 2023, the successor to the Windows Production PCA 2011 and the certificate whose rollout Section~\ref{sec:removal} measures, was added after review. The Microsoft Option ROM UEFI CA 2023, which signs only add-in-card firmware, is not included. The sample does not include classes with device lives beyond about ten years, such as industrial control systems, medical devices, vehicles, HSM firmware, and satellites, and it has no stratum whose artifacts must verify for decades, such as ePassport or qualified electronic-signature certificates. The omitted device classes have longer lives and more often lack a field-update path, so including them would add anchors coded like the firmware stratum; leaving them out understates the firmware result rather than inflating it.

\begin{table}[htbp]
\centering
\small
\begin{tabular}{@{}lrl@{}}
\toprule
Stratum & $n$ & Role in the design \\
\midrule
UEFI/firmware & 14 & Non-updatable and slow-firmware anchors \\
Root stores & 6 & Long validity, store-updatable contrast \\
Code signing & 4 & Long-lived artifacts, timestamp dependence \\
Timestamping & 3 & Whether $\tau_a$ is genuinely post-quantum \\
DNSSEC & 3 & Short-rollover contrast \\
\midrule
Total & 30 & \\
\bottomrule
\end{tabular}
\caption{Pilot strata.}
\label{tab:sample}
\end{table}

\paragraph{Sources.} Microsoft Secure Boot certificates were taken from Microsoft's published certificate objects~\cite{ms_secureboot_objects} and deployment and expiry guidance~\cite{ms_kb5036210,ms_kb5062710,ms_kb5079373}; web PKI roots from the Mozilla-derived CA bundle~\cite{mozilla_bundle}; DNSSEC anchors from IANA~\cite{iana_anchors} and the live root zone; platform roots from vendor security documentation; and public TSA chains from operator repositories. The appendix lists every anchor with its key algorithm.

\subsection{Measured migration times}
\label{sec:ymeasured}

No public trust anchor has yet been migrated to a post-quantum algorithm, so no post-quantum migration time can be measured. Completed classical transitions give the closest available evidence, and we use them to code $Y_a$ (Table~\ref{tab:ymeasured}). We distinguish key rollovers, in which a new key of the same kind replaces the old one, from algorithm migrations, in which every verifier must first learn a new algorithm. A post-quantum migration is an algorithm migration.

\begin{table}[htbp]
\centering
\small
\begin{tabular}{@{}>{\raggedright\arraybackslash}p{0.22\linewidth} p{0.56\linewidth} r@{}}
\toprule
Transition & Interval & Years \\
\midrule
\multicolumn{3}{@{}l}{\emph{Key and root rollovers}} \\
ISRG Root X1 (RSA) & Created 4 June 2015 to trusted by all major root programs, August 2018~\cite{letsencrypt2016,letsencrypt2018} & 3.2 \\
 & Created to expiry of the cross-signed ISRG Root X1 certificate, 30 September 2024; Let's Encrypt had stopped serving that chain on 6 June 2024~\cite{letsencrypt2020,letsencrypt2023} & 9.3 \\
ISRG Root X2 (ECDSA) & Generated 4 September 2020 to trusted by Android, from Android 14 (October 2023); Let's Encrypt expected about five years to wide trust~\cite{letsencrypt2020x2,letsencrypt_compat} & 3.1 \\
Root KSK-2017 & Generated 27 October 2016 to revocation of KSK-2010 (11 January 2019) and its removal from the root zone (March 2019); the rollover was postponed by one year~\cite{iana_ceremonies,icann_ksk2019,iana_anchors} & 2.2--2.4 \\
Root KSK-2024 & Generated 26 April 2024 to the scheduled revocation of KSK-2017 on 11 January 2027~\cite{iana_ceremonies,iana_rollover,icann_ksk2026} & 2.7 \\
Secure Boot 2023 CAs & Windows UEFI CA 2023 issued 13 June 2023 to the census date, with devices still lacking the 2023 certificates~\cite{ms_kb5036210,ms_kb5079373} & $\ge3.4$ \\
\midrule
\multicolumn{3}{@{}l}{\emph{Algorithm migration: SHA-1 to SHA-2 signatures}} \\
Public TLS & SHA-2 standardized (FIPS 180-2, August 2002) to rejection of SHA-1 certificates by Chrome 56 (January 2017), which Firefox phased in from version 51 the same month~\cite{fips180_2,chrome_sha1_2016,mozilla_sha1_2017} & 14.4 \\
 & Microsoft deprecation policy (12 November 2013) to the same rejection; CAs stopped SHA-1 issuance on 1 January 2016~\cite{ms_adv2880823,cabf_ballot118} & 3.2 \\
Windows code signing & Same policy to SHA-2-only signing of updates for legacy Windows (August 2019) and retirement of SHA-1-signed content (3 August 2020)~\cite{ms_adv2880823,ms_kb4472027} & 5.8--6.7 \\
\midrule
\multicolumn{3}{@{}l}{\emph{Distrust of an existing root family}} \\
Symantec roots & Chrome's proposal (March 2017) to full distrust in Chrome 70 (October 2018)~\cite{chrome_symantec_intent2017,chrome_symantec2017} & 1.6 \\
\bottomrule
\end{tabular}
\caption{Migration times measured from classical trust-anchor transitions. KSK-2024's interval runs to a scheduled date; the Secure Boot transition is unfinished.}
\label{tab:ymeasured}
\end{table}

Three regularities matter for coding. First, a new root reaches every major trust store in about three years whether it uses RSA or ECDSA (3.2 and 3.1 years for ISRG Root X1 and X2), but retiring the old chain took three times as long. Second, the SHA-1 retirement took 3.2--6.7 years from the deprecation decision to enforcement, but 14.4 years from the availability of the replacement algorithm; most of an algorithm migration happens before anyone decides to enforce it. Third, removal is fast when a store operator decides on it: Chrome distrusted the Symantec roots in 1.6 years. Removal speed bounds how quickly a store can stop accepting an anchor, not how quickly the ecosystem can replace it.

For root-store, code-signing and timestamping anchors we code $Y_a\in[3,9]$: the lower end is the time a new root took to reach every major root program, and the upper end the time until the old chain could be retired. The range also covers the 3.2--6.7 years the SHA-1 retirement took from deprecation to enforcement, since post-quantum deprecation decisions are being taken now~\cite{nistir8547,eo14412}. Both measured intervals start when the successor root was created, so counting the range from the census date assumes that a post-quantum successor is created at that date; where none exists yet, the range is a lower bound. It is a scenario range drawn from classical precedents, not a measured post-quantum migration time. Post-quantum signatures also bring obstacles none of these transitions had, among them much larger keys and signatures, verification code that boot ROMs and older firmware lack, and new certification, so the range is more likely to be too short than too long. Counted instead from the post-quantum standard (FIPS 204, August 2024), the SHA-1 precedent would put completion about 12 years after the census; Section~\ref{sec:robust} tests $Y_a^+=12$. For the current root KSK we code $Y_a\in[2.5,5]$: measured key rollovers took 2.2--2.7 years, and the upper end allows for an algorithm rollover, which the root zone has never performed. The Secure Boot transition shows that even a classical firmware-anchor rollover is not complete after 3.4 years; we use the supported-population range $Y_a\in[5,14]$ only in Section~\ref{sec:policy}, because the firmware anchors are coded $u_a=0$ (below).

\subsection{Coding rules}

$X_a$ is coded from verifier acceptance behavior, with a written rationale per anchor; it is not \texttt{notAfter}. $u_a$ is coded from four update classes: \emph{field} (trust store updated by OS, browser, or resolver software), \emph{firmware} (device firmware update), \emph{hardware} (the root is fused or held in read-only storage, so only hardware replacement changes it), and \emph{none} (no update path is documented for the coded population). Field and firmware give $u_a=1$; hardware and none give $u_a=0$. $L_a$ is coded as a range from the class of artifact the anchor signs directly: intermediate CA certificates for roots, signed software, timestamp tokens (record life), and DNSSEC signatures (weeks). $\tau_a$ is $1$ only for post-quantum evidence of prior existence; RFC~3161 tokens do not count. $w_a$ uses an ordinal map (global 1.0, regional 0.5, vendor 0.2, niche 0.05) and is reported only as a sensitivity check alongside unweighted results. DNSKEYs have no \texttt{notAfter}, so DNSSEC horizons are coded from the rollover schedule; KSK-2017, retired from signing when the root KSK rollover was completed on 11 October 2026~\cite{icann_ksk2026}, is coded until its scheduled revocation on 11 January 2027~\cite{iana_rollover}. A validator enforces schema and cross-field invariants, for example that $u_a=0$ implies $Y_a=\infty$ and that $X_a=R_a+D_a$ where a shipment window is coded.

\paragraph{Firmware anchors.} For platform, OEM and Microsoft Secure Boot anchors the coded population is the installed base that will never receive post-quantum verification code. A device shipped in 2029 is supported for some years, but its firmware support ends long before its service life does, and the coded horizon runs to the end of service. All fourteen are coded $u_a=0$. For OEM and platform roots this follows from the absence of a documented field rotation path. For the six Microsoft CAs it follows from what a post-quantum migration requires: adding a classical 2023 certificate to \texttt{db} is a data write, but verifying a post-quantum signature requires new verification code in the firmware, and out-of-support devices receive no firmware. These are the same machines as the out-of-support Dell, HP and Lenovo devices, and are coded the same way. All six Microsoft CAs sit in the same devices, so they share one device life, $D_a=10$.

\paragraph{Shipment window.} Devices that trust the firmware anchors are still being sold, and two vendors in the census have begun to add post-quantum verification. Since March 2024 HP's fifth-generation Endpoint Security Controller, on select business PCs, verifies firmware with both RSA and the hash-based scheme LMS~\cite{hp2024esc,hp_qrc}, and Dell's embedded controller is reported to verify its own firmware with LMS~\cite{pt2026pc}. That is adoption on new models; it leaves the classical key in place on every device without the new controller, so both rows are coded like the others. Microsoft's plan for Secure Boot takes the same form. Its requirements for manufacturers, updated in November 2026 after the census date, make post-quantum Secure Boot optional in Windows 27H2 and target the 2028 release cycle for making it the default on new systems. They add seven post-quantum CAs in addition to the existing certificates, let one boot image carry both its classical signature and a composite ML-DSA-87 with ECDSA P-384 signature, and accept an image when any applicable signature is valid~\cite{ms_pqcsb2026}. Nothing in them removes the RSA CAs, so devices that ship with post-quantum Secure Boot still accept classical signatures under those CAs. What the plan bounds is the shipment of devices that cannot verify a post-quantum signature at all, and a 2028 default on qualifying devices is consistent with the coded window. The horizon of each firmware anchor is therefore the last shipment date plus device life, $X_a=R_a+D_a$, with $D_a$ coded at 7--10 years from vendor support lives. We code $R_a=3$, taking 2030, the CNSA~2.0 date for exclusive use of post-quantum algorithms in software and firmware signing~\cite{cnsa2}, as the earliest plausible date at which devices with classical-only roots stop shipping. Civilian markets are not bound by that date, so $R_a=3$ is optimistic; Section~\ref{sec:robust} reports $R_a\in\{0,3,6\}$. Because firmware does not evaluate validity periods (Section~\ref{sec:expiry}), the 2023 Microsoft CAs are coded by the same rule as the 2011 CAs rather than from their \texttt{notAfter} dates. The expired 2011 CAs still ship: Dell has provisioned both the 2011 and the 2023 certificates on new platforms since late 2024~\cite{dell_sbfaq}. Nothing shows that they will ship until 2030, however, and they may well stop before the 2023 CAs do, so Section~\ref{sec:robust} also reports $R_a=0$ for the 2011 CAs alone. The Apple boot root is coded $R_a=0$: its certificate is documented only from an A12-era Boot ROM, and no public source shows it in current Apple chips, so its horizon is the device life of devices already sold, which understates its exposure if current chips still carry it. Opaque OEM keys have no certificate, so their $D_a$ is a device-life lower bound.

\section{Results}
\label{sec:results}

Two parts of the pilot are reported in appendices: the relation between exposure and how public an anchor is (Appendix~\ref{sec:obs}), and the outcomes of the four hypotheses written into the protocol before the contrast strata were coded (Appendix~\ref{sec:hyp}).

\subsection{Certificate expiry is not the trust horizon}
\label{sec:expiry}

\begin{figure}[htbp]
\centering
\includegraphics[width=\linewidth]{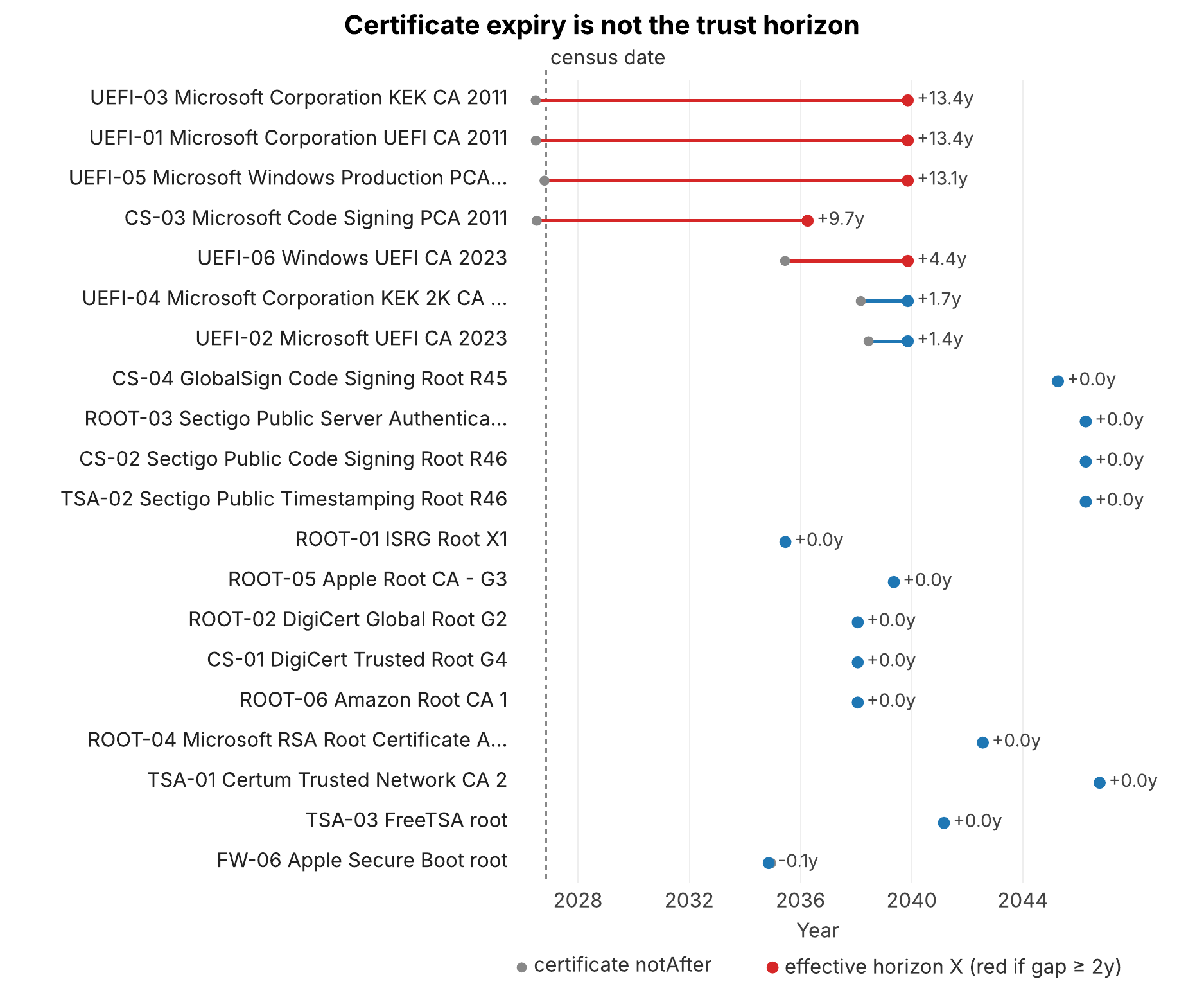}
\caption{Certificate \texttt{notAfter} (grey) versus coded effective trust horizon $X_a$ (red where the gap is at least two years) for every anchor with a certificate. For still-shipping firmware anchors $X_a=R_a+D_a$. Vendor firmware keys and DNSKEYs have no \texttt{notAfter} and are omitted. The Apple boot root is the one anchor coded slightly short of its \texttt{notAfter}, because it is coded with no further shipment.}
\label{fig:horizon}
\end{figure}

By the census date, all three 2011 Microsoft Secure Boot certificates had passed \texttt{notAfter}: the KEK CA by 139 days (24 June 2026), the third-party UEFI CA by 136 days (27 June 2026), and the Windows Production PCA by 22 days (19 October 2026)~\cite{ms_kb5062710}. Devices that have not received the 2023 certificates continue to boot normally~\cite{ms_kb5079373}, because firmware generally does not evaluate certificate validity periods when verifying a signature~\cite{exelbierd2026}. ESET's July 2026 analysis of eleven old Microsoft-signed UEFI shims confirms the point independently: the third-party UEFI CA's expiry had no effect on verification, and binaries it signed remain trusted for as long as the certificate stays in \texttt{db} and the binaries are not revoked in \texttt{dbx}~\cite{eset2026}. A device whose \texttt{db} still contains a 2011 CA will therefore accept a signature under that key after a CRQC exists, regardless of expiry. Devices that do not receive the 2023 certificates keep booting but can no longer install boot-related security updates that require them~\cite{ms_kb5079373}, so their \texttt{db} and \texttt{dbx} contents stay as they are (Figure~\ref{fig:horizon}, Table~\ref{tab:fw}).

The behavior is not specific to firmware. Android intentionally does not use the \texttt{notAfter} field of trust anchors, which allowed Let's Encrypt to keep older Android devices working through a cross-sign from an expired root~\cite{letsencrypt2020}. Code signing behaves the same way. In a check made three days after the census date, on 13 November 2026, on a managed Windows~11 machine (version 23H2, build 22631), five Microsoft files whose signing certificates chain to the Microsoft Code Signing PCA 2011, which expired on 8 July 2026, still verified as valid through their timestamps, although their own signing certificates had expired in March 2024. The PCA was not in the machine's store of distrusted certificates. The census therefore codes the PCA, an intermediate CA and the only non-root in its stratum, to the expiry of the root it chains to, Microsoft Root Certificate Authority 2011 (22 March 2036), $X_a=9.4$, which is itself a lower bound. Wherever verifiers ignore expiry, the certificate date is at most a lower bound on the trust horizon. Trust does not expire when a certificate does; it expires when the last verifier stops accepting it.

The 2023 successors carry \texttt{notAfter} dates in 2035 and 2038 (Windows UEFI CA 2023: 13 June 2035; Microsoft UEFI CA 2023: 13 June 2038; KEK 2K CA 2023: 2 March 2038), but for the same reason those dates do not bound their acceptance. The 2023 transition is a classical rollover that extends classical trust; it is not a post-quantum migration.

We read the Secure Boot variables of one out-of-support device directly. On 30 November 2026, a first-generation Microsoft Surface Laptop (2017), whose last firmware update (UEFI 138.3732.768) was released on 20 April 2021, was running Windows~11 version 24H2 (build 26100), installed outside Microsoft's hardware requirements, with Secure Boot enforcing. Its \texttt{db} held both expired 2011 CAs, the Windows Production PCA 2011 and the UEFI CA 2011, and the PCA 2011 was not in \texttt{dbx}, so the device still accepts boot code signed under either key. Windows Update had added the Windows UEFI CA 2023 and the Microsoft UEFI CA 2023 to \texttt{db}, but not the KEK 2K CA 2023: the device's KEK held the KEK CA 2011, expired since June 2026, and not the successor that Microsoft's guidance assigns to signing future \texttt{db} and \texttt{dbx} updates~\cite{ms_cve202324932}. The update mechanism explains the split. Any KEK may sign updates to \texttt{db} and \texttt{dbx}, so Windows Update could add the 2023 \texttt{db} certificates under the 2011 KEK; a new KEK must instead be signed by the platform key, which the device manufacturer holds~\cite{ms_sbkeys2024}. For a Surface the manufacturer is Microsoft itself, and no such update had been applied to this model. The same device shows that a population without post-quantum verification code can still change which classical keys it trusts. Windows Update added the 2023 \texttt{db} certificates after the model's firmware support had ended, and Microsoft offers revocation of the Windows Production PCA 2011 through \texttt{dbx}~\cite{ms_cve202324932}. Such devices can therefore remove an individual classical key, and where they still receive operating-system updates the coded $X_a$ of a 2011 CA is an upper bound for them. What they cannot do is remove classical trust as a whole: every key they can verify is classical, so revoking all of them would leave them unable to boot. The coding $u_a=0$ records this second capability, the ability to verify a post-quantum signature, not the first. On Microsoft's own hardware, five and a half years after its last firmware update, expiry did not end trust, the successor was adopted without the predecessor being removed (Section~\ref{sec:removal}), and the key needed to deliver a later revocation was not replaced. The device also shows where the $u_a=0$ coding draws its line: Windows could still write new classical certificates to this firmware, but it cannot add post-quantum verification code to it. The same device repeats the code-signing result above on an unmanaged, current build (Windows~11 Pro, build 26100). Ten Microsoft files signed under the Code Signing PCA 2011 verified as valid through their timestamps, with signing certificates that had expired between July 2019 and June 2026, among them a Surface Dock firmware updater whose certificate expired in July 2019. The PCA was in neither store of distrusted certificates, and the PCA certificate embedded in the files carries a 4096-bit RSA key.

\begin{table}[htbp]
\centering
\footnotesize
\setlength{\tabcolsep}{4pt}
\begin{tabular}{@{}lllrrrrll@{}}
\toprule
Anchor & Certificate / key & Alg. & \texttt{notAfter} & $R_a$ & $D_a$ & $X_a$ & Update & Obs. \\
\midrule
UEFI-01 & Microsoft Corporation UEFI CA 2011 & RSA-2048 & 2026-06-27 & 3 & 10 & 13 & none & public \\
UEFI-02 & Microsoft UEFI CA 2023 & RSA-2048 & 2038-06-13 & 3 & 10 & 13 & none & public \\
UEFI-03 & Microsoft Corporation KEK CA 2011 & RSA-2048 & 2026-06-24 & 3 & 10 & 13 & none & partial \\
UEFI-04 & Microsoft Corporation KEK 2K CA 2023 & RSA-2048 & 2038-03-02 & 3 & 10 & 13 & none & partial \\
UEFI-05 & Microsoft Windows Production PCA 2011 & RSA-2048 & 2026-10-19 & 3 & 10 & 13 & none & public \\
UEFI-06 & Windows UEFI CA 2023 & RSA-2048 & 2035-06-13 & 3 & 10 & 13 & none & public \\
FW-01 & Dell firmware update signing key & RSA-2048 & --- & 3 & 8 & 11 & none & partial \\
FW-02 & HP firmware update signing key & RSA & --- & 3 & 8 & 11 & none & partial \\
FW-03 & Lenovo firmware update signing key & --- & --- & 3 & 8 & 11 & none & opaque \\
FW-04 & Supermicro BIOS/BMC signing key & RSA-4096 & --- & 3 & 8 & 11 & hardware & partial \\
FW-05 & Android Verified Boot root key & RSA & --- & 3 & 8 & 11 & hardware & partial \\
FW-06 & Apple Secure Boot root & RSA-4096 & 2034-12-14 & 0 & 8 & 8 & hardware & partial \\
FW-07 & ChromeOS verified boot root key & RSA-8192 & --- & 3 & 9 & 12 & hardware & partial \\
FW-08 & NVIDIA GPU firmware signing key & RSA-3072 & --- & 3 & 7 & 10 & hardware & partial \\
\bottomrule
\end{tabular}
\caption{The UEFI/firmware stratum. All rows are coded for the out-of-support installed base with $u_a=0$ and $Y_a=\infty$, and $X_a=R_a+D_a$ (years). --- in the algorithm column marks a key whose algorithm is not public. The Dell, HP, Supermicro and NVIDIA algorithms are from public documentation~\cite{dell_poweredge2021,hp_esc_fips,supermicro_secfeat,kernel_nova}; HP's Endpoint Security Controller library verifies RSA signatures with 2048- or 3072-bit moduli, and some Dell server BIOS images are reported to use 3072; the Android key is RSA with a size chosen per manufacturer~\cite{aosp_avbtool}, the ChromeOS root key is 8192 bits~\cite{vboot_readme}, and the Apple boot root is RSA-4096, from the certificate burned into the Boot ROM~\cite{levin_iboot}. Apple's Boot ROM certificate expires in 2034; the coded horizon assumes no further shipment, because the certificate is documented only from an A12-era Boot ROM. The key sizes of the six Microsoft CAs were read from the certificates Microsoft publishes~\cite{ms_secureboot_objects}.}
\label{tab:fw}
\end{table}

\subsection{Certificate lifetime predicts acceptance, not exposure}

Table~\ref{tab:strata} compares the strata at $Z=6$ (November 2032). On the unmitigated window $W^\circ$, the ranking follows certificate lifetime: timestamping (11.87 years) and code signing (8.60) lead, root stores follow (7.10), and UEFI/firmware is lowest among the non-DNSSEC strata (5.64). Sectigo's roots run to 2046 and FreeTSA's to 2041, while the firmware anchors are coded at $X_a=8$--$13$.

\begin{figure}[htbp]
\centering
\includegraphics[width=0.82\linewidth]{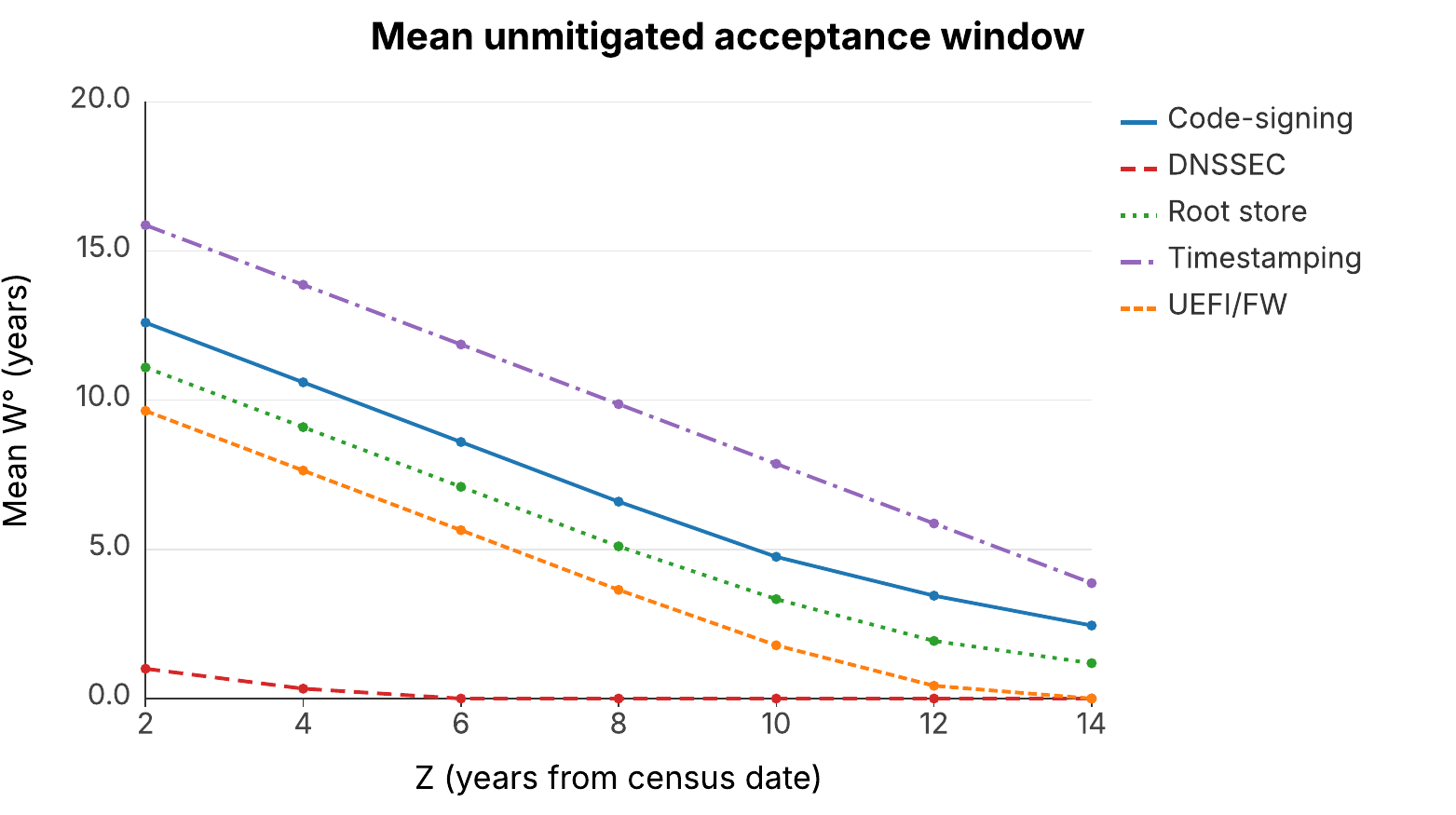}\\[6pt]
\includegraphics[width=0.82\linewidth]{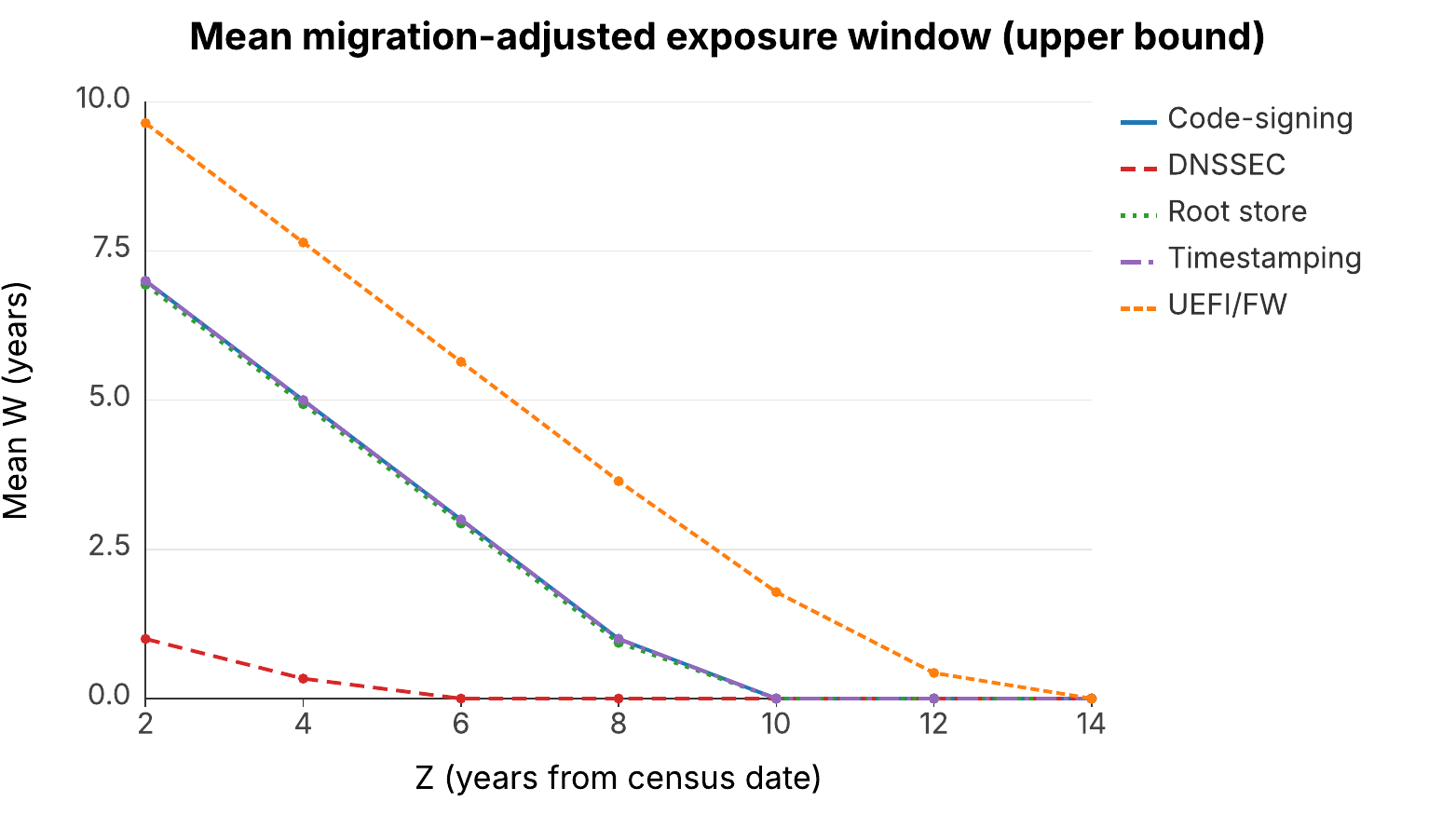}
\caption{Mean unmitigated acceptance window $W^\circ$ (top) and mean migration-adjusted exposure window $W^+$ (bottom) by stratum, as functions of $Z$. Long-lived, field-updatable strata dominate the top panel and shrink in the bottom one. Line styles differ because the code-signing and timestamping curves coincide in the bottom panel.}
\label{fig:curves}
\end{figure}

Once migration is counted, the picture changes. All fourteen firmware anchors are definitely exposed, with a mean window of 5.64 years, because none has an update path for the coded population. No anchor in the other strata is definitely exposed, but with measured migration times none is clear either, except the DNSSEC anchors: every root-store, code-signing and timestamping anchor has a migration range of 3--9 years that straddles $Z$, so its window lies between zero and about three years (Figure~\ref{fig:curves}). The contrast between strata is therefore between certain and uncertain exposure, not between exposed and clear. An earlier coding with root-store migration of 2--5 years cleared the whole stratum; the measured rollovers in Table~\ref{tab:ymeasured} do not support that range.

\begin{table}[htbp]
\centering
\small
\begin{tabular}{@{}lrrrrr@{}}
\toprule
Stratum & $n$ & Exposed & Uncertain & Mean $W^\circ$ & Mean $W$ (band) \\
\midrule
UEFI/firmware & 14 & 14 & 0 & 5.64 & 5.64 \\
Root stores & 6 & 0 & 6 & 7.10 & 0.00--2.93 \\
Code signing & 4 & 0 & 4 & 8.60 & 0.00--3.00 \\
Timestamping & 3 & 0 & 3 & 11.87 & 0.00--3.00 \\
DNSSEC & 3 & 0 & 0 & 0.00 & 0.00 \\
\bottomrule
\end{tabular}
\caption{Exposure by stratum at $Z=6$ years (November 2032). $W^\circ$ ignores migration; $W$ retires field-updatable anchors when migration completes. Values in years.}
\label{tab:strata}
\end{table}

\subsection{Exposure as a function of $Z$}

\begin{figure}[htbp]
\centering
\includegraphics[width=0.82\linewidth]{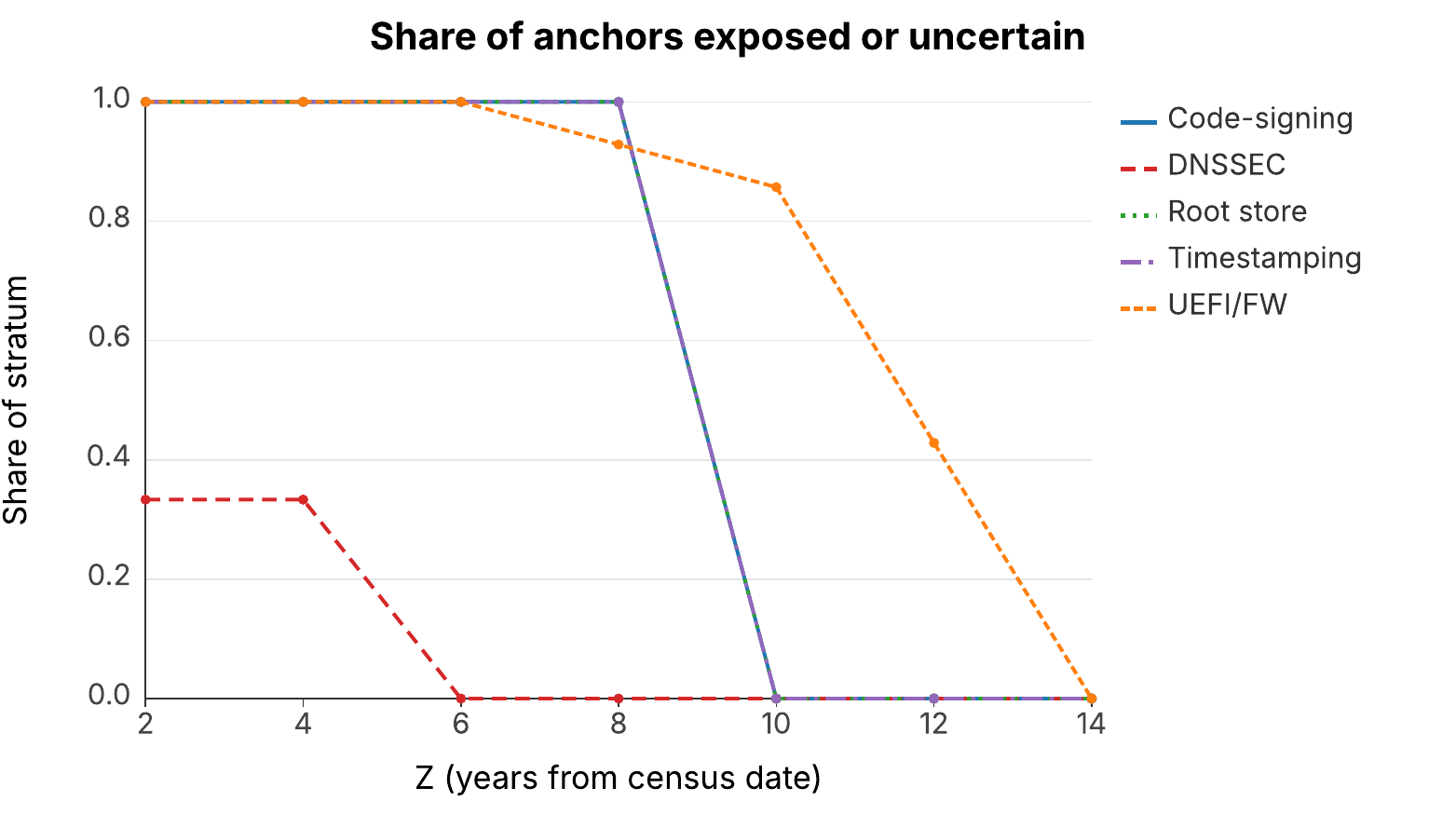}
\caption{Share of each stratum exposed or uncertain, by $Z$. Field-updatable strata leave the chart once their migration ranges end; firmware exposure from $Z=8$ on depends on the shipment window.}
\label{fig:fraction}
\end{figure}

Table~\ref{tab:overall} reports exposure across horizons. The earliest horizons matter if a CRQC arrives as soon as some now expect (Section~\ref{sec:related}). At $Z=2$ (November 2028), 28 of the 30 anchors are definitely exposed; the two that are clear are DNSSEC keys already being rolled over. Every root-store, code-signing and timestamping anchor stays definitely exposed until $Z=3$ (late 2029), because no migration coded for them is shorter than three years, so a CRQC in 2029 would find all of them still trusted. The current root KSK becomes uncertain from $Z=2.5$, so 27 of the 30 anchors are definitely exposed throughout the period before late 2029. From $Z=4$ (November 2030) the 14 firmware anchors are the only ones definitely exposed, so the firmware result does not depend on the six- and eight-year horizons used below. At $Z=6$ (November 2032), 14 anchors are definitely exposed and 13 uncertain, and at $Z=8$ (November 2034) 13 and 13; the unweighted exposed-anchor fraction is 0.47--0.90 and 0.43--0.87, and the weighted fraction 0.37--0.87 and 0.33--0.82. The band width comes from migration-time ranges straddling $Z$, not from uncertainty about $Z$. Because the coded migration ranges are lower bounds on removal (Section~\ref{sec:addremove}), an uncertain anchor is not one that is likely to be clear; measured to removal, its window would be longer. From $Z=10$ every field-updatable anchor is clear under its coded migration range, which ends by then; no fleet-wide removal of a predecessor in these classes has been observed (Table~\ref{tab:stages}), so this rests on the coded range alone, and the remaining exposure is in firmware: 12 anchors at $Z=10$, 6 at $Z=12$, none at $Z=14$ (Figure~\ref{fig:fraction}). The firmware counts from $Z=8$ on depend on the shipment window $R_a$: with $R_a=0$ only 7 firmware anchors are definitely exposed at $Z=8$ (Section~\ref{sec:robust}).

\begin{table}[htbp]
\centering
\small
\begin{tabular}{@{}rrrrrrrr@{}}
\toprule
$Z$ & Year & Exposed & Uncertain & $F$ unweighted & $F$ weighted & Mean $W$ & Mean $W^\circ$ \\
\midrule
2 & 2028.9 & 28 & 0 & 0.93 & 0.91 & 4.95--7.62 & 10.09 \\
4 & 2030.9 & 14 & 14 & 0.47--0.93 & 0.37--0.91 & 3.57--5.75 & 8.22 \\
6 & 2032.9 & 14 & 13 & 0.47--0.90 & 0.37--0.87 & 2.63--3.92 & 6.39 \\
8 & 2034.9 & 13 & 13 & 0.43--0.87 & 0.33--0.82 & 1.70--2.12 & 4.59 \\
10 & 2036.9 & 12 & 0 & 0.40 & 0.32 & 0.83 & 2.92 \\
12 & 2038.9 & 6 & 0 & 0.20 & 0.27 & 0.20 & 1.63 \\
14 & 2040.9 & 0 & 0 & 0.00 & 0.00 & 0.00 & 0.95 \\
\bottomrule
\end{tabular}
\caption{Exposure across horizons for all 30 anchors. Bands treat uncertain anchors as clear (lower) or exposed (upper).}
\label{tab:overall}
\end{table}

\subsection{The signature Mosca gap}
\label{sec:mosca}

Table~\ref{tab:mosca} evaluates the signature Mosca gap at $Z=6$ and $Z=8$ with $L_a$ coded as a range. The gap is not evaluated for the fourteen firmware anchors (Section~\ref{sec:gapdef}). At $Z=6$, every code-signing anchor ($G$ from 2 to 13 years) and every timestamping anchor (7 to 23) fails the gap: signed software and timestamped records are relied on for years, longer than the time left between the end of migration and $Z$. None of these anchors is definitely exposed on $W$ (Table~\ref{tab:strata}); even where their verifiers retire them in time, the artifacts they signed cannot be retired with them. This is the separation the model is built to show: in Table~\ref{tab:twobytwo} these anchors sit in the right-hand column whichever row their retirement date puts them in, the firmware anchors in the bottom-right cell, and DNSSEC in the top-left. DNSSEC passes: its signatures are valid for weeks. At $Z=8$ the timestamping anchors still fail, code signing becomes uncertain, and root stores remain uncertain.

Root-store anchors are uncertain at both horizons ($G$ from 0 to 13 at $Z=6$). A root directly signs intermediate CA certificates and revocation data, not leaf certificates. Let's Encrypt's current intermediates are valid for three years, shortened from five~\cite{letsencrypt2024}, and other CAs' run longer. Whether this matters depends on whether intermediates must outlive the root's retirement. If the root is distrusted, its intermediates stop validating with it and the cost is breakage rather than exposure; if intermediates are kept valid until they expire, the root must stay trusted that long.

\begin{table}[htbp]
\centering
\small
\begin{tabular}{@{}lrrcrcc@{}}
\toprule
& & & \multicolumn{2}{c}{$Z=6$} & \multicolumn{2}{c}{$Z=8$} \\
\cmidrule(lr){4-5}\cmidrule(l){6-7}
Stratum & $n$ & $u_a=0$ & F/U/P & $G$ band & F/U/P & $G$ band \\
\midrule
UEFI/firmware & 14 & 14 & --- & n/e & --- & n/e \\
Root stores & 6 & 0 & 0/6/0 & $0$ to $13$ & 0/6/0 & $-2$ to $11$ \\
Code signing & 4 & 0 & 4/0/0 & $2$ to $13$ & 0/4/0 & $0$ to $11$ \\
Timestamping & 3 & 0 & 3/0/0 & $7$ to $23$ & 3/0/0 & $5$ to $21$ \\
DNSSEC & 3 & 0 & 0/0/3 & $-5.98$ to $-0.94$ & 0/0/3 & $-7.98$ to $-2.94$ \\
\bottomrule
\end{tabular}
\caption{Signature Mosca gap $G_a=L_a+Y_a-Z$. F/U/P counts field-updatable anchors that fail, are uncertain, or pass over their coded $L_a$ and $Y_a$ ranges; $G$ bands are in years.}
\label{tab:mosca}
\end{table}

No coded anchor has $\tau_a>0$, so the evidence-requirement term is untested by the pilot. The three timestamping anchors are classical RFC~3161 chains. Hash-linked timestamping, evidence records and transparency logs~\cite{haber1991,rfc4998,opentimestamps,rfc6962,sigstore2022} exist, but no anchor's verifiers require them, and as deployed the transparency logs rely on classically signed tree heads (Section~\ref{sec:related}).

\subsection{Adoption is not removal}
\label{sec:removal}

Table~\ref{tab:addremove} sets the adoption of each successor against the removal of its predecessor for six classical transitions.

\begin{table}[htbp]
\centering
\small
\begin{tabular}{@{}>{\raggedright\arraybackslash}p{0.2\linewidth} >{\raggedright\arraybackslash}p{0.35\linewidth} >{\raggedright\arraybackslash}p{0.37\linewidth}@{}}
\toprule
Transition & Successor adopted & Predecessor removed \\
\midrule
DST Root CA X3 $\to$ ISRG Root X1 & Trusted by all major root programs after 3.2 years~\cite{letsencrypt2018} & Cross-sign expired after 9.3 years~\cite{letsencrypt2023}; never removed from older Android trust stores, which ignore expiry~\cite{letsencrypt2020} \\
Root KSK-2010 $\to$ KSK-2017 & Signing the root zone 2.0 years after generation~\cite{icann_ksk2019} & Revoked January 2019, yet still a trust anchor for 3.5\% of signaling resolvers in July 2026, 9.7 years after its successor was generated~\cite{verisign2026ksk} \\
Root KSK-2017 $\to$ KSK-2024 & Trusted by 91.3\% of signaling resolvers 51 days after it entered the root zone, three weeks after the 30-day hold-down ended; above 95\% after about 500 days~\cite{verisign2025ksk,verisign2026ksk} & Revocation scheduled for 11 January 2027~\cite{iana_rollover} \\
Windows Production PCA 2011 $\to$ Windows UEFI CA 2023 & 86\% of Microsoft's managed fleet after 70 days, 97\% by August 2026~\cite{ms_insidetrack2026} & Revocation through \texttt{dbx} offered since 2024 as an opt-in step, with enforcement to be announced~\cite{ms_revoke2024,ms_cve202324932}; not applied on the out-of-support device we examined (Section~\ref{sec:expiry}) \\
Microsoft UEFI CA 2011 $\to$ UEFI CA 2023 & Same rollout & CA not revoked; eleven vulnerable shims it had signed were revoked individually in June 2026~\cite{eset2026} \\
SHA-1 $\to$ SHA-2 (public TLS) & CAs stopped SHA-1 issuance on 1 January 2016~\cite{cabf_ballot118} & Browsers rejected SHA-1 certificates from January 2017; Chrome kept an exception for locally installed roots until 2019~\cite{chrome_sha1_2016} \\
\bottomrule
\end{tabular}
\caption{Adoption of the successor versus removal of the predecessor in classical trust transitions.}
\label{tab:addremove}
\end{table}

Once pushed, adoption reached most verifiers within weeks to about three years in every case. No removal was observed to finish. The nearest case, the expiry of Let's Encrypt's cross-sign, came 9.3 years after its successor root was created, and older Android devices still accept the old root; removal is incomplete after 7.5 years in the best-instrumented case, and for both Microsoft 2011 Secure Boot CAs it has not been required at all. Only the SHA-1 transition removed trust soon after adoption, and it did so because browsers forced it. The pattern has a structural cause. Removal breaks things that adoption does not: a verifier that drops an anchor too early loses service at once, while one that keeps it too long loses nothing until an attacker uses the key. Microsoft leaves revocation of the PCA 2011 to enterprises because revocation stops older boot media from working~\cite{ms_cve202324932}. Removal is also invisible: nothing alerts an operator that a revoked root key is still in a resolver's trust anchors. The incentives favor keeping classical anchors, and only an enforced removal overcomes them.

Browser root programs have begun to schedule such removals. Mozilla removes the websites trust bit when a root's key material is 15 years old, and Chrome applies the same limit~\cite{mozilla_mrsp29,mozilla_rootlifecycle,sectigo_rootlifecycle}. On that schedule, taking each certificate's start date as the age of its key, three of the five census TLS roots in the Mozilla bundle (ISRG Root X1, DigiCert Global Root G2 and Amazon Root CA 1) leave Firefox and Chrome between April 2029 and mid-2030, before $Z=4$ and five to nine years before their \texttt{notAfter} dates; the ancillary analysis reports this sensitivity. Chrome removes DigiCert Global Root G2 sooner, on 15 September 2027, when it begins to admit at most two active TLS roots per CA~\cite{digicert_rootstrategy}. The coded horizons do not use these dates, because $X_a$ runs to the last verifier, and other stores, and clients that no longer update, keep a root until it expires. No firmware anchor in the census has a comparable schedule.

The one practical break of a signature primitive shows the lag being used. Forged certificates from MD5 collisions were demonstrated in 2008~\cite{stevens2009}. The certificate that let Flame pose as Windows Update, found in 2012, was obtained by having Microsoft's Terminal Server Licensing Service, where MD5 signatures had been overlooked, sign a colliding certificate~\cite{fillinger2015}. Stronger hash functions had long been adopted elsewhere in the same hierarchy; the attack went to the part of it where the broken one had not been removed.

``Removal'' in Table~\ref{tab:addremove} is not one event, and the rows do not all record the same one. Table~\ref{tab:stages} separates five stages, each stricter than the last. Every transition has passed the first two. Only the first KSK rollover and the SHA-1 retirement reached the fourth through distrust, and DST Root CA X3 reached it through expiry, among verifiers that check expiry; for none is there evidence of the fifth. The 9.3-year figure for Let's Encrypt is a stage-2 event, the CA ceasing to depend on the old root; the old root itself left verifiers by expiry, where expiry is checked at all. Exposure under \HNFL{} ends only at stage 5.

\begin{table}[htbp]
\centering
\small
\begin{tabular}{@{}r >{\raggedright\arraybackslash}p{0.30\linewidth} >{\raggedright\arraybackslash}p{0.58\linewidth}@{}}
\toprule
 & Stage & Transitions in Table~\ref{tab:addremove} that reached it \\
\midrule
1 & Successor deployed to verifiers & All six \\
2 & Predecessor no longer used to sign & All six: cross-sign retired 2024; KSK-2010 in 2018 and KSK-2017 in 2026; the 2011 Secure Boot CAs at expiry in 2026~\cite{exelbierd2026}; SHA-1 issuance ended 2016 \\
3 & Operator or store distrusts the predecessor & KSK-2010 (revoked 2019) and SHA-1 (2017). KSK-2017 is scheduled for 2027. PCA 2011 is opt-in only, and the UEFI CA 2011 is not revoked. DST Root CA X3 ended by expiry in 2021~\cite{letsencrypt2023}, not by distrust \\
4 & Updated verifiers reject it & KSK-2010; SHA-1; DST Root CA X3 where expiry is checked \\
5 & No verifier accepts it & None shown. KSK-2010 is still reported by about 3.5\% of signaling resolvers, and older Android still accepts DST Root CA X3. An out-of-support Surface Laptop examined in November 2026 still trusts both 2011 \texttt{db} CAs (Section~\ref{sec:expiry}) \\
\bottomrule
\end{tabular}
\caption{Stages of retirement for a classical trust anchor. Migration reports usually stop at stage 1 or 2.}
\label{tab:stages}
\end{table}

This is why the migration range coded for root-store, code-signing and timestamping anchors, 3--9 years, produces uncertain rather than clear status in Table~\ref{tab:strata}. Its lower end is an adoption time (ISRG Root X1 reaching every root program) and its upper end a stage-2 time (expiry of the X1 cross-sign); the date of last verifier acceptance is unknown. The uncertain band in the census is the gap between adoption and the end of classical signing. An adoption metric would report these anchors as migrated at the lower end; their exposure ends at stage 5, at the upper end or later.

\subsection{Verifiers that do not update}
\label{sec:residual}

The model codes field-updatable anchors for the verifiers that can update, and the worst-case scenario in Section~\ref{sec:robust} asks what happens to those that cannot. Table~\ref{tab:residual} collects published measurements of how large that residual population has been after past transitions.

\begin{table}[htbp]
\centering
\small
\begin{tabular}{@{}>{\raggedright\arraybackslash}p{0.25\linewidth} p{0.47\linewidth} r@{}}
\toprule
Population & Measure & Share \\
\midrule
Android devices (system trust store) & Without ISRG Root X1, which shipped in Android 7.1.1 (December 2016), September 2020~\cite{letsencrypt2020own} & 33.8\% \\
 & Same, July 2023~\cite{letsencrypt2023} & 6.1\% \\
DNSSEC resolvers (RFC 8145 signals) & Not trusting the new KSK at the October 2018 roll~\cite{huston2018ksk} & 4--5\% \\
 & Not signaling KSK-2024, about 500 days after its publication~\cite{verisign2026ksk} & $<5\%$ \\
 & Still configured with KSK-2010, revoked January 2019, as of July 2026~\cite{verisign2026ksk} & 3.5\% \\
DNSSEC users (RFC 8509 sentinel) & Tests with sentinel support showing KSK-2024 not loaded, May--July 2026~\cite{huston2026ksk} & $\approx30\%$ \\
RIPE Atlas probes & KSK-2024 not loaded, 5 October 2026: 47 of 1{,}277 probes~\cite{huston2026ksk} & 3.7\% \\
Networks after the 2026 roll & DNSSEC validation fell by 10\% or more (660 of 13{,}538) or by 50\% or more (58)~\cite{huston2026kskafter} & 4.9\% / 0.4\% \\
Microsoft managed Windows fleet (about 500{,}000 devices) & Secure Boot 2023 certificates not applied, after 70 days and as of August 2026~\cite{ms_insidetrack2026} & 14\% / 3\% \\
\bottomrule
\end{tabular}
\caption{Measured sizes of verifier populations that did not update after a trust-anchor transition. Resolver-side and user-side DNSSEC measures count different things and disagree.}
\label{tab:residual}
\end{table}

Three points follow. First, the residual is never zero. Every population with a central update mechanism left a few percent behind years after its transition, and Microsoft's own managed fleet, the best case for Secure Boot, left 3\%, a long tail that Microsoft describes as meeting-room systems and virtual machines~\cite{ms_insidetrack2026}. Second, where trust stores update only with the operating system the residual is far larger: a third of active Android devices lacked a root four years after it shipped. Android 14 moved the root store into a module that Google can update without an operating-system update~\cite{android_conscrypt}, but ISRG Root X2 is trusted only from Android 14 on~\cite{letsencrypt_compat}, so every earlier Android device still in use is in the same position for it. Third, stale trust lasts. Seven and a half years after KSK-2010 was revoked, 3.5\% of signaling resolvers still reported its key tag among their configured trust anchors. For \HNFL{} this is the case that matters: a verifier that still holds a retired classical key as a trust anchor accepts forgeries under it, whatever the operator considers the key's status.

The measurements are of whole populations, not of individual anchors, so the coding sheet does not assign them per anchor, and the DNSSEC measures differ by a factor of six or more depending on whether resolvers or users are counted. Where a source gives two dated readings of the same residual, Table~\ref{tab:tail} sets them side by side. Three of the four decay. The share of Android devices lacking ISRG Root X1 halved about every 1.1 years; at that rate about 3\% still lacked the root when Let's Encrypt retired the cross-sign in September 2024, and the share reaches 1\% only in 2026, more than nine years after the root shipped. The share of resolvers not yet listing KSK-2024 halved in at most 1.5 years. The fourth does not decay. Huston read about 0.5\% of signaling resolvers still listing the revoked KSK-2010 from Verisign's plot of March 2025~\cite{huston2026may}, and Verisign reported about 3.5\% in July 2026~\cite{verisign2026ksk}. The two readings come from different authors and from a population of signaling resolvers that changes, so the size of the rise is uncertain, but the share did not fall. Verisign suggests that KSK-2010 most likely persists because operating-system software still ships it~\cite{verisign2025ksk}: a new installation can bring a revoked key back.

\begin{table}[htbp]
\centering
\small
\begin{tabular}{@{}>{\raggedright\arraybackslash}p{0.34\linewidth} >{\raggedright\arraybackslash}p{0.2\linewidth} >{\raggedright\arraybackslash}p{0.2\linewidth} >{\raggedright\arraybackslash}p{0.18\linewidth}@{}}
\toprule
Residual population & Earlier reading & Later reading & Change \\
\midrule
Android devices lacking ISRG Root X1~\cite{letsencrypt2020own,letsencrypt2023} & 33.8\% (September 2020) & 6.1\% (July 2023) & Halves every 1.1 years \\
Signaling resolvers not listing KSK-2024~\cite{verisign2025ksk,verisign2026ksk} & 8.7\% (51 days after publication) & Below 5\% (about 500 days) & Halves in at most 1.5 years \\
Microsoft managed fleet without the 2023 certificates~\cite{ms_insidetrack2026} & 14\% (70 days into the rollout) & 3\% (August 2026) & Interval not published \\
Signaling resolvers still listing the revoked KSK-2010~\cite{huston2026may,verisign2026ksk} & About 0.5\% (March 2025) & About 3.5\% (July 2026) & Higher at the later date \\
\bottomrule
\end{tabular}
\caption{Residual populations with two dated readings. Each rate is a two-point fit with no error estimate.}
\label{tab:tail}
\end{table}

Removal is therefore not a one-way process, and a single half-life would misdescribe it. The quantity to measure is the survival curve of classical trust, $1-r_a(t)$, with its floor and any rebound. The operators hold the daily series behind these readings; published per anchor, they would replace this table with curves. Concurrent work at Verisign formalizes this time dimension for classical certificate status as vulnerability windows and exposure costs~\cite{kaliski2026vuln,osterweil2026exposure}. The \HNFL{} window differs in having no status endpoint: no revocation or freshness mechanism reaches a forgery capability once a CRQC exists, so removal, not status distribution, bounds exposure.

These residuals do settle how to read the worst-case scenario below: a residual of a few percent of verifiers, and much more for consumer devices without independent trust-store updates, is the normal outcome of a transition, so the exposed counts in Table~\ref{tab:fixed} describe populations that exist.

\subsection{Which keys are most exposed to a first CRQC}
\label{sec:attack}

Table~\ref{tab:attack} ranks the anchors by target priority at $Z=6$. The six highest-priority anchors are the six Microsoft Secure Boot CAs, the 2011 and 2023 UEFI CAs, KEKs and Windows boot-loader CAs. All six are RSA-2048, in the tier a first CRQC can reach soonest, and all are definitely exposed, so their value is a point rather than a band ($V=7$). The Apple boot root follows ($V=2$). It is RSA-4096 with SHA-384, read from the certificate Apple burns into its Boot ROM~\cite{levin_iboot}, and is coded with no further shipment; a successor root referenced by newer APTickets is not publicly documented. The ChromeOS root ranks eighth ($V=1.2$): its key is RSA-8192, in the last tier, and it is weighted as a vendor key, since breaking it reaches one platform's devices. The Android Verified Boot root ranks lower because its key is held per manufacturer, so breaking one key reaches one vendor's devices; it is weighted as a vendor key, and its RSA key size is also chosen per manufacturer. No TLS, code-signing or timestamping anchor exceeds $V=3$ even at its upper bound, and only two of them are in tier 1: the TLS roots DigiCert Global Root G2 and Amazon Root CA 1. The same six Microsoft keys share the highest score at $Z=8$. It does not depend on the ordinal weights unless a TLS root is weighted at more than about 2.3 times a Microsoft boot CA, and even then only at its upper bound. If the expired 2011 CAs stop shipping at the census date, their value falls to 4, and the three 2023 CAs lead alone at 7; every Microsoft CA still outranks the upper bound of every field-updatable anchor.

\begin{table}[htbp]
\centering
\small
\setlength{\tabcolsep}{4pt}
\begin{tabular}{@{}r >{\raggedright\arraybackslash}p{0.33\linewidth} lllr@{}}
\toprule
Rank & Anchor & Capability & Key & Tier & $V$ (band) \\
\midrule
1= & UEFI-01 Microsoft Corporation UEFI CA 2011 & Code execution at boot & RSA-2048 & 1 & 7.00 \\
1= & UEFI-02 Microsoft UEFI CA 2023 & Code execution at boot & RSA-2048 & 1 & 7.00 \\
1= & UEFI-03 Microsoft Corporation KEK CA 2011 & Changes to db and dbx & RSA-2048 & 1 & 7.00 \\
1= & UEFI-04 Microsoft Corporation KEK 2K CA 2023 & Changes to db and dbx & RSA-2048 & 1 & 7.00 \\
1= & UEFI-05 Microsoft Windows Production PCA 2011 & Code execution at boot & RSA-2048 & 1 & 7.00 \\
1= & UEFI-06 Windows UEFI CA 2023 & Code execution at boot & RSA-2048 & 1 & 7.00 \\
7 & FW-06 Apple Secure Boot root & Code execution at boot & RSA-4096 & 3 & 2.00 \\
8 & FW-07 ChromeOS verified boot root & Code execution at boot & RSA-8192 & 3 & 1.20 \\
\midrule
15= & ROOT-02, ROOT-06 & TLS impersonation & RSA-2048 & 1 & 0.00--3.00 \\
15= & CS-01 to CS-04 & Signed code execution & RSA-4096 & 3 & 0.00--3.00 \\
15= & ROOT-03, ROOT-04 & TLS impersonation & RSA-4096 & 3 & 0.00--3.00 \\
15= & TSA-02 Sectigo Public Timestamping Root R46 & Backdated signatures & RSA-4096 & 3 & 0.00--3.00 \\
\bottomrule
\end{tabular}
\caption{Target priority $V_a=w_a W_a(Z)$ at $Z=6$, highest-ranked anchors and the highest-ranked field-updatable anchors. The other vendor-weighted firmware keys, including the per-manufacturer Android root, rank 9= to 14. Anchors are sorted by the lower end of $V$, then the upper end; tied values share a rank, marked $=$, and are listed by cost tier and anchor. The full ranking at $Z=6$ and $Z=8$ is produced by the ancillary \texttt{analyze.py}.}
\label{tab:attack}
\end{table}

\paragraph{Like-for-like populations.} Table~\ref{tab:attack} compares unlike populations: firmware rows are coded for verifiers that cannot update, field-updatable rows for verifiers that can. Table~\ref{tab:likeforlike} codes every anchor for the same kind of population. Among verifiers that can update, the Microsoft CAs become a band, because their supported-population migration range of 5--14 years straddles $Z$; its upper end, $V=7$, is still more than twice that of any field-updatable anchor. Among verifiers that cannot update, the boot CAs stay ahead for a remaining device life $D$ of up to twelve years. At $D=13$, the horizon coded for the Microsoft CAs themselves, seven field-updatable anchors draw level with them, among them the two root KSKs, which a resolver that cannot update holds as static trust anchors. The firmware lead among non-updating verifiers is therefore the three-year shipment window and nothing else. Boot-level anchors rank at least as high as any other class in every view, and strictly higher in all but the longest-lived residual populations.

\begin{table}[htbp]
\centering
\small
\begin{tabular}{@{}lrrrrr@{}}
\toprule
Population coded & \shortstack[r]{Microsoft\\boot CAs} & \shortstack[r]{Other\\firmware} & \shortstack[r]{TLS\\roots} & \shortstack[r]{Code\\signing} & \shortstack[r]{Time-\\stamping} \\
\midrule
As coded (mixed) & 7.00 & 2.00 & 0.00--3.00 & 0.00--3.00 & 0.00--3.00 \\
Verifiers that can update & 0.00--7.00 & 2.00 & 0.00--3.00 & 0.00--3.00 & 0.00--3.00 \\
Cannot update, $D=8$ & 7.00 & 2.00 & 2.00 & 2.00 & 2.00 \\
Cannot update, $D=10$ & 7.00 & 2.00 & 4.00 & 4.00 & 4.00 \\
Cannot update, $D=11$ & 7.00 & 2.00 & 5.00 & 5.00 & 5.00 \\
Cannot update, $D=13$ & 7.00 & 2.00 & 7.00 & 7.00 & 7.00 \\
\bottomrule
\end{tabular}
\caption{Highest target priority $V$ in each anchor group at $Z=6$ when every anchor is coded for the same kind of verifier population. ``Can update'' restores the supported-population migration range of the Microsoft CAs; ``cannot update'' applies the worst-case scenario of Section~\ref{sec:robust} with remaining device life $D$ (years). Firmware roots fixed in hardware, and OEM keys with no documented rotation path, have no updatable population and keep their coded value.}
\label{tab:likeforlike}
\end{table}

\paragraph{What a forgery buys.} The firmware anchors do not all do the same thing. A \texttt{db} certificate (the two UEFI CAs, the Production PCA 2011 and the Windows UEFI CA 2023) authorizes boot images directly. A KEK authorizes changes to \texttt{db} and \texttt{dbx}~\cite{ms_kb5062710}, so a forged KEK signature is one step removed: it lets an attacker enroll a certificate of their own or withdraw a revocation, after which boot images follow. That path is longer but reaches further, because it also takes over the revocation mechanism a defender would use. OEM firmware-update keys authorize replacement of the firmware itself. The platform key at the top of each vendor's hierarchy is not in the census. The six Microsoft CAs are also trusted by the same machines, so ranks 1--6 are six keys to one population, not six populations; the ranking orders the keys an adversary could choose among and does not add up their reach.

\paragraph{Ranking populations rather than keys.} Since one forgeable key is enough to reach a device, a verifier population is worth the largest $V_a$ among the anchors it trusts, not their sum. Grouped that way at $Z=6$ and sorted as in Table~\ref{tab:attack}, PCs with UEFI Secure Boot lead at $V=7$ through any of the six Microsoft CAs; the Dell, HP and Lenovo firmware keys reach subsets of the same machines at $V=1$. Apple devices (2), ChromeOS devices (1.2), Android devices and Supermicro servers (1 each) and NVIDIA accelerators (0.8) follow, then TLS clients, code-signing verifiers and timestamp relying parties at 0--3 each, whose upper ends exceed every population but PCs; DNSSEC resolvers are clear. These populations overlap as well, since a PC is also a TLS client and a code-signing verifier, so the list ranks routes into a device rather than disjoint shares of devices. At the level of populations one leads, not six, and its lead over the rest is the same as that of the top key.

The capability behind each class of key also differs, in both directions. A forged boot signature runs below the operating system on every device that trusts the key and persists across reinstallation, and it needs no position on the network. It does need a way to place the forged binary on the boot path, which means administrative or physical access to the device: it is a means of persistence and of defeating boot-time controls, not of entry. A forged TLS certificate needs a position on the network path instead, impersonates a server only to clients the attacker can intercept, and works only until the root is removed. A forged code-signing or update signature can be a means of entry. Flame used one to pose as Windows Update (Section~\ref{sec:removal}), which makes software-update chains, not boot chains, the one class with a precedent. All four census code-signing anchors are RSA-4096, in the last cost tier, including the Microsoft Code Signing PCA 2011, an intermediate CA under which Windows still accepts timestamped signatures after its expiry (Section~\ref{sec:expiry}).

\paragraph{The weakest key in the chain.} Cost tiers belong to the anchor's own key, but a forger needs only the cheapest key in a chain the verifier accepts. A TLS forger does not have to factor an RSA-4096 root: breaking a subordinate CA is enough, and Let's Encrypt's RSA intermediates under ISRG Root X1, an RSA-4096 root, are RSA-2048~\cite{letsencrypt2024}. Intermediates rotate every few years, so each one is exposed for a short time, but at any time there is one to break. Code signing is cheaper still. Because Windows accepts a signature under an expired signing certificate when it carries a timestamp (Section~\ref{sec:expiry}), a forger needs only the private key of some expired signing certificate in a trusted chain, whose public key is embedded in every binary it signed, and the key of a trusted timestamping authority. With both, a backdated signature verifies, and neither key is the root's. The tiers therefore overstate the cost of a TLS or code-signing forgery, and classical timestamps, far from limiting exposure, extend it. The ranking does not change, because target priority does not use the tier.

Two further considerations are outside the model. A forgery that is used can be observed, and so reveals that the capability exists, whereas decrypting harvested traffic reveals nothing; an adversary with scarce machine time may prefer the second. The ranking says nothing about that choice, or about targets outside the census such as cryptocurrency keys. The 2023 Microsoft CAs rank as high as the 2011 CAs because both are RSA-2048, firmware ignores expiry, and both are coded as still shipping; if the 2011 CAs stop shipping first, the 2023 CAs lead alone (Section~\ref{sec:robust}). Within trust anchors, the statement the census supports is that boot-level keys are the highest-priority targets that are both cheap to break and certain to stay trusted, and that they are not the anchors migration programs measure.

\subsection{Robustness}
\label{sec:robust}

\paragraph{Shipment window.} Table~\ref{tab:ship} re-runs the analysis with $R_a\in\{0,3,6\}$ for the still-shipping firmware rows. The $Z=6$ result does not depend on it, as long as devices sold at the census date stay in service for a full device life; the paragraph after next tests that. Every later result does depend on it. If shipment of classical-only devices stopped at the census date ($R_a=0$), 7 of the 14 firmware anchors would be exposed at $Z=8$ and none at $Z=10$; if it continues to 2032 ($R_a=6$), 13 of the 14 remain exposed at $Z=12$, all but the Apple root, which is coded with no further shipment in every case. A statement that no anchor is exposed by late 2038 is therefore an artifact of assuming that shipment stops, and the earliest date at which exposure ends is set by procurement, not by migration.

\paragraph{Earlier end of shipment for the 2011 CAs.} The three expired 2011 CAs may stop shipping before the 2023 CAs do. Setting $R_a=0$ for them alone leaves the $Z=6$ result unchanged (14 firmware anchors exposed) and lowers the count to 13 at $Z=8$, 9 at $Z=10$ and 3 at $Z=12$. In the target-priority ranking the 2011 CAs fall to $V=4$ and the three 2023 CAs lead alone at $V=7$.

\paragraph{Horizon of the Microsoft CAs.} Even with $R_a=0$, the coded horizon of the six Microsoft CAs gives devices sold at the census date a full ten-year life, so it counts them among the devices that will never verify a post-quantum signature. A coder who counts only devices already out of support at the census date gives the CAs a few years instead, as the second coder in Section~\ref{sec:limits} did. Setting all six to a common $X_a$ with no shipment window shows where the result turns. At $Z=6$ they are definitely exposed for any $X_a$ above 6 and clear at 6 or below, which leaves the other 8 firmware anchors exposed; at $Z=8$ they need $X_a$ above 8. The six-year result therefore holds for the Microsoft CAs if any PC that cannot verify a post-quantum boot signature is still in service in November 2032, and holds for the other eight firmware anchors either way. If it does not, the Microsoft CAs also leave the top of the target-priority ranking.

\paragraph{Slower migration.} Raising $Y_a^+$ from 9 to 12 years for the root-store, code-signing and timestamping anchors, which is the SHA-1 standard-to-enforcement interval counted from FIPS 204, leaves the $Z=6$ and $Z=8$ results unchanged. At $Z=10$, 11 of these 13 anchors become uncertain instead of clear, and the number of anchors accepted more than ten years after the census rises from 12 to 23 at the upper bound.

\begin{table}[htbp]
\centering
\small
\begin{tabular}{@{}rcccc@{}}
\toprule
$R_a$ & $Z=6$ & $Z=8$ & $Z=10$ & $Z=12$ \\
\midrule
0 & 14 & 7 & 0 & 0 \\
3 (coded) & 14 & 13 & 12 & 6 \\
6 & 14 & 13 & 13 & 13 \\
\bottomrule
\end{tabular}
\caption{Definitely exposed anchors (all firmware) by remaining shipment window $R_a$ and horizon $Z$, in years. The 13 uncertain anchors at $Z=6$ and $Z=8$ are unaffected.}
\label{tab:ship}
\end{table}

\paragraph{Vendor-key trust horizons.} The five OEM and device-vendor firmware keys have no certificate, and their device life is a lower bound. Setting all five to a common $X_a$ shows that the $Z=6$ result does not depend on it (14 definitely exposed for any value from 7 to 12), but that the $Z=8$ result does: 8 anchors are definitely exposed at $X=7$ or $8$ and 13 at $X\ge9$. At $Z=10$, 8 are exposed for $X\le10$ and 13 at $X=12$.

\paragraph{Algorithm-specific break.} Published resource estimates are lower for 256-bit elliptic-curve discrete logarithms than for RSA-2048~\cite{gidney2025,google2026ecc}. Only one census anchor with a published algorithm is elliptic-curve (ROOT-05, P-384), and how its cost compares with RSA-2048 is not settled, which is why it sits in tier 2. Evaluating it at $Z-\delta$ for $\delta\in\{0,1,2\}$ asks what an earlier break would do, without assuming one, and changes little: it stays uncertain at $Z=6$ and $8$ and becomes uncertain rather than clear at $Z=10$ when $\delta=2$. No firmware key in the census is documented as elliptic-curve; one, Lenovo's, has no published algorithm, and it is definitely exposed at $Z=6$ and $8$ in any case. The opposite correction, a later break for the thirteen anchors with RSA-4096 or larger keys, would shorten their windows; we do not model it, so the single $Z$ is conservative for those anchors.

\paragraph{Worst-case verifier populations.} The firmware anchors are coded for their worst-case verifier population, the installed base that cannot update; the field-updatable anchors are coded for the population that can. To test the asymmetry, we re-code every field-updatable anchor for a residual verifier population that cannot update its trust store (for example, out-of-support phones, appliances, and embedded TLS clients) and accepts the anchor until $\min(X_a,D)$, where $D$ is that population's remaining device life. A resolver that holds a root KSK as a static trust anchor ignores the key's scheduled revocation, as the KSK-2010 residual shows (Section~\ref{sec:residual}), so for the two root KSKs acceptance runs to $D$. The root ZSK is not a trust anchor: resolvers validate it through the KSK, and it is in the census only as a short-lived signing-key contrast. Table~\ref{tab:fixed} reports the number of anchors per stratum whose residual population would be exposed.

\begin{table}[htbp]
\centering
\small
\begin{tabular}{@{}rrccccc@{}}
\toprule
$D$ & $Z$ & UEFI/FW & Root & Code signing & Timestamping & DNSSEC \\
\midrule
6 & 6 & 14/14 & 0/6 & 0/4 & 0/3 & 0/3 \\
8 & 6 & 14/14 & 6/6 & 4/4 & 3/3 & 2/3 \\
8 & 8 & 13/14 & 0/6 & 0/4 & 0/3 & 0/3 \\
10 & 8 & 13/14 & 6/6 & 4/4 & 3/3 & 2/3 \\
10 & 10 & 12/14 & 0/6 & 0/4 & 0/3 & 0/3 \\
12 & 10 & 12/14 & 5/6 & 3/4 & 3/3 & 2/3 \\
\bottomrule
\end{tabular}
\caption{Worst-case verifier scenario: anchors whose residual non-updatable population is exposed, for remaining device life $D$ and horizon $Z$ (years). Anchors already coded $u_a=0$ are unchanged.}
\label{tab:fixed}
\end{table}

Whenever $D$ exceeds $Z$, residual populations of nearly every root-store, code-signing and timestamping anchor are exposed, and so are those of both root KSKs. The cap at $X_a$ is itself conservative for verifiers that ignore expiry, such as older Android~\cite{letsencrypt2020}. Exposure at long horizons is carried by verifier populations without an update path. For firmware and platform roots that population is the whole out-of-support installed base; for other anchors it is a residual of a few percent of verifiers or more (Section~\ref{sec:residual}). Measuring that share per anchor, rather than per population, is the task for a full census.

\paragraph{Fixed horizons and the CRQC distribution.} Twelve anchors, all firmware, have a migration-adjusted acceptance horizon more than ten years after the census date (about 2036.9); none exceeds fifteen years. No field-updatable anchor exceeds ten years, because its horizon is capped by $Y_a^+=9$; with $Y_a^+=12$, eleven do. The 2025 Mosca--Piani survey puts the likelihood of a CRQC within ten years at 28--49\%, between an optimistic and a pessimistic reading of respondents' answers~\cite{moscapiani2025}. The survey counts its horizons from its own date, which precedes the census, so these twelve anchors are still trusted at the survey's ten-year mark. Read at face value, the survey's respondents put the chance of a CRQC while these anchors are still trusted at roughly one in four to one in two; this is a reading of an expert survey, not a probability for any anchor. We do not compute a full probability of exposure per anchor, which would need the full survey distribution.

\paragraph{Results follow from coding.} Exposure status tracks how public an anchor is, but that gradient restates a coding rule (Appendix~\ref{sec:obs}), and it is not the only result that follows from coding. The stratum ranking on $W$ follows from $u_a$ and $Y_a$, both single-coder judgments: firmware anchors are certain to be exposed because they are coded $u_a=0$, and the other strata are uncertain because their migration range is wide. What the census adds is the evidence behind each code, recorded per anchor in the coding sheet, and the sensitivity of each headline to the codes that drive it.

\section{Policy: implied start dates under EO 14412}
\label{sec:policy}

EO 14412 requires federal high-value assets and high-impact systems to use post-quantum key establishment by 31 December 2030 and post-quantum signatures by 31 December 2031~\cite{eo14412}; OMB Memorandum M-26-15 implements it for agencies and excludes national security systems~\cite{omb_m2615}. These are end dates, and a CRQC in 2029 would precede both. For national security systems, the NSA advised on 2 December 2026, after the census date, that owners, operators and vendors immediately accelerate the transition. Its announcement singles out firmware signatures and hardware roots of trust, whose algorithms may be difficult or impossible to update after acquisition, and warns that failing to require quantum-resistant protection at acquisition could require costly hardware replacement~\cite{nsa_pr2026}. The accompanying advisory, after standing up post-quantum certificate authorities, tells operators to update configurations to remove references to old certificate chains or trust anchors, and, once products are upgraded, not to leave non-PQC defaults in place~\cite{nsa_pp264956}. Both points are this paper's: the firmware anchors are the hardest to replace, and a migration is finished only when the old anchors are gone. With $T_{\mathrm{kem}}=2031.0$, $T_{\mathrm{sig}}=2032.0$ and latest starts $t^{\mathrm{start}}=T-Y$,
\begin{equation}
t^{\mathrm{start}}_{\mathrm{sig}}<t^{\mathrm{start}}_{\mathrm{kem}} \iff Y_{\mathrm{sig}}-Y_{\mathrm{kem}}>T_{\mathrm{sig}}-T_{\mathrm{kem}}=1.
\end{equation}
The later signature deadline is a later start signal only if signature migration is no more than a year slower than key-establishment migration.

For the Microsoft Secure Boot CAs the supported-population range is $Y_{\mathrm{sig}}\in[5,14]$, consistent with a classical rollover that is unfinished after 3.4 years (Table~\ref{tab:ymeasured}). We take this ecosystem-wide range as a lower bound for an agency, which cannot move a firmware root before its vendors ship firmware that supports post-quantum signatures. With an assumed $Y_{\mathrm{kem}}\in[3,5]$, $t^{\mathrm{start}}_{\mathrm{sig}}\in[2018,2027]$ and $t^{\mathrm{start}}_{\mathrm{kem}}\in[2026,2028]$: the signature start comes first except at the low end, $Y_{\mathrm{sig}}\in[5,6]$. Measured from the census date (2026.86), the latest signature start $T_{\mathrm{sig}}-Y_{\mathrm{sig}}$ has already passed for any $Y_{\mathrm{sig}}$ longer than 5.1 years, which is all but the lowest part of the firmware range. For root-store anchors, $Y_{\mathrm{sig}}\in[3,9]$ gives $t^{\mathrm{start}}_{\mathrm{sig}}\in[2023,2029]$, which overlaps $t^{\mathrm{start}}_{\mathrm{kem}}$. The reversal is a property of slow-migrating anchor classes, not of signatures in general, and it does not depend on $Z$; $Y_{\mathrm{kem}}$ is assumed, not measured. There is, however, a structural reason to expect $Y_{\mathrm{sig}}>Y_{\mathrm{kem}}$. Exposure to harvest-now, decrypt-later ends for a session as soon as both ends negotiate a post-quantum key exchange, even while classical key exchange stays enabled for older peers: it ends at adoption. Exposure to forgery ends only when verifiers stop accepting classical signatures: it ends at removal. Measured by what ends each exposure, key-establishment migration is an adoption time and signature migration a removal time, and Section~\ref{sec:removal} shows the second running years behind the first. This qualifies the argument that signature migration should come first~\cite{ivezic_sigfirst}: the measured ranges support it for firmware anchors and do not establish it for web roots. For national security systems, CNSA~2.0 already puts software and firmware signing first, preferring post-quantum algorithms by 2025 and requiring them exclusively by 2030~\cite{cnsa2}.

Two further points follow from the results. A deadline that requires \emph{use} of post-quantum signatures, as EO 14412 does, is an adoption deadline; NIST's disallowance of quantum-vulnerable algorithms after 2035 is a removal deadline~\cite{nistir8547}, and Section~\ref{sec:removal} suggests it is the one that bounds \HNFL{} exposure. The same distinction applies to hybrid and composite signatures, and to firmware signed with both RSA and LMS, as on HP's fifth-generation controller: these are adoption, and they end exposure only when verifiers stop accepting a signature that is classical only. And no deadline reaches a non-updatable anchor. Three things can. The first is procurement that stops the shipment of hardware with classical-only roots~\cite{cnsa2}, which Ivezic also recommends~\cite{ivezic_sigsupply}; Table~\ref{tab:ship} shows that it determines exposure from 2036 on. The others are post-quantum evidence of prior existence for artifacts that must outlive the break, and planned retirement of the installed base.

\paragraph{What a migration report should include.} If removal rather than adoption ends exposure, a signature-migration program should report, for each class of trust anchor: the share of verifiers that accept post-quantum signatures; the share that reject classical signatures under the anchor, which is $r_a(t)$; the share of devices with no field-update path; the number of classical anchors still accepted anywhere in the estate; the age and remaining service life of the installed base that still accepts them; and whether artifacts that must outlive the break carry post-quantum evidence of prior existence. Most migration reporting stops at the first.

\section{Limitations}
\label{sec:limits}

\begin{itemize}
\item The sample is purposive and inflates the firmware stratum; it supports stratum-level comparisons and mechanisms, not prevalence estimates. It omits classes with device lives beyond about ten years (industrial control, medical, automotive, HSM firmware, satellites) and has no stratum with decades-long artifact lives, such as ePassport or qualified electronic-signature certificates, where the signature Mosca gap would be largest. Both omissions are more likely to understate exposure than to overstate it.
\item The census covers public anchors only. It omits anchors inside an organization's own estate, such as TPM endorsement-key roots used for device attestation, identity-provider signing keys for SAML assertions and JSON Web Tokens, and private PKI and internal code signing. An organization applying the model has to code these itself.
\item All anchors were coded by one coder. The protocol's second coding of 20\% of the sample was made twice, by AI systems rather than people, on six rows with every judgment field blank: by GLM-5.3 (Z.ai), in a session with no memory of the work, and by DeepSeek V4.1 Flash, given only a codebook rewritten without hypotheses, results or coded values, in a folder outside the project, with a session log showing it opened nothing else. DeepSeek matched 40 of our 42 categorical judgments, and both coded the ChromeOS root as a vendor key, which we adopted, as we adopted GLM's coding of the Dell key as partially documented (Appendix~\ref{sec:obs}). GLM placed every trust horizon within two years of ours; DeepSeek did not, because it read three rules differently. It coded the TLS root to its last browser removal rather than its last verifier, added verifier lag to the code-signing and timestamping roots, and coded the Microsoft UEFI CA 2011 and the Dell key only for devices already out of support, without the shipment window, which makes both clear at $Z=6$ (status matches ours on three of six rows, five under its recorded alternatives). The firmware result therefore rests on counting devices still shipping with classical-only verification among those that will never verify a post-quantum signature. Microsoft's announced post-quantum CAs are added alongside the RSA CAs and do not end that shipment (Section~\ref{sec:census}), and the protocol now states this rule and the last-verifier rule explicitly. Both second coders gave longer shelf lives than ours for code signing and timestamping, so our signature Mosca gaps are conservative. The passes are a check on reproducibility and on ambiguities in the rules, not an estimate of human coding reliability, which remains deferred to the full census.
\item Migration times are measured from classical transitions. The one algorithm migration measured, SHA-1 to SHA-2, took 3.2--6.7 years from decision to enforcement but 14.4 years from standard to enforcement. Which clock a post-quantum migration will follow is not yet known, so we code the shorter and test the longer. The ranges are counted from the census date although the measured intervals start at the creation of the successor, so they are lower bounds wherever no post-quantum successor exists yet. Post-quantum signatures also add obstacles no classical transition had: much larger keys and signatures, and verification code that boot ROMs and older firmware cannot run, so some devices must be replaced rather than updated. The ranges are therefore more likely too short than too long (Section~\ref{sec:ymeasured}).
\item The shipment window $R_a=3$ is assumed from the CNSA~2.0 date, not measured, and applied alike to the expired 2011 CAs and their 2023 successors; the Apple root is coded with no further shipment because its presence in current chips is undocumented. The window is optimistic for civilian markets, which that date does not bind; results from $Z=8$ on depend on it, and Table~\ref{tab:ship} reports $R_a=0$ and $R_a=6$.
\item Seven firmware rows have no public X.509 certificate. Their device life is a lower bound, and the five vendor firmware-key rows are coded at low confidence.
\item Field-updatable anchors are coded for their updatable population, and the worst-case scenario shows that the stratum contrast depends on this. The non-updating share is measured for whole verifier populations (Android trust stores, DNSSEC resolvers, one managed Windows fleet), not per anchor, and the DNSSEC measures disagree by method.
\item $L_a$ is coded as a range per anchor from the class of artifact the anchor signs directly, not measured per artifact. The root-store result depends on whether intermediates are kept valid past the root's retirement.
\item The target priority uses ordinal verifier weights and three coarse cost tiers, and one firmware key has no published algorithm, while two more are RSA keys whose size is not pinned down. It ranks anchors by reach and duration. It does not estimate how many verifiers an attack would reach, it leaves out the access an attacker needs in order to use a forged signature and the cost of revealing the capability, and it ignores what each attacker wants. As coded it compares populations that cannot update with populations that can; compared like for like, the lead of the boot keys holds only for residual device lives of up to about twelve years. Tiers describe the anchor's own key, not the cheaper intermediate, leaf and timestamping keys in its chains. The adoption--removal comparison rests on six transitions, two of them still in progress.
\item The treatment of $Z$ is coarse: a single break time for RSA-2048 with an offset for the one elliptic-curve anchor, and a comparison of fixed horizons with two points of the Mosca--Piani distribution rather than a probability of exposure per anchor.
\item Timestamping anchors are general-purpose roots serving TSA chains, so the stratum is a service chain, not a distinct anchor population. No anchor has $\tau_a>0$, so the evidence-requirement term is untested.
\item Verifier weights are ordinal and do not correct for overlap between anchors trusted by the same devices. Weighted results are a sensitivity check. $Y_{\mathrm{kem}}$ in Section~\ref{sec:policy} is assumed.
\end{itemize}

\section{Conclusion}

Signature migration does not end when post-quantum anchors are adopted; it ends when classical ones are removed, and past transitions show that removal lags by years, stalls a few percent short, or is never required. Among trust anchors, the boot-level keys at the top of Table~\ref{tab:attack} are the highest-priority targets that are both cheap to break and certain to stay trusted; TLS roots match them only among clients that cannot update and stay in service for thirteen years or more. Both claims point at the same anchors, and neither is visible to a migration program that counts adoption. HNFL exposure can be measured anchor by anchor, and the measurements change what looks urgent. Certificate expiry understates trust horizons wherever verifiers ignore it, as UEFI firmware and older Android do. Certificate lifetime ranks anchors by how long they would be accepted, but migration changes the ranking. All fourteen firmware anchors are definitely exposed six years after the census, in November 2032, as long as devices that cannot verify a post-quantum signature stay in service past then, and thirteen at eight years under any shipment window longer than a year. Were a CRQC to arrive before late 2029, as some now expect, at least 27 of the 30 anchors would still be trusted when it did. Long-lived, field-updatable roots are not safe either: measured classical rollovers took up to nine years to complete, so their exposure at six and eight years is uncertain rather than cleared. The signature Mosca gap identifies a problem that retirement does not solve. Code-signing and timestamping anchors fail it even where their verifiers could retire them in time, because the artifacts they sign must outlive the break, which makes post-quantum evidence of prior existence a security control rather than a clerical detail. From 2036 on the dominant variable is how long devices with classical-only roots keep shipping. Deadline-based policy reaches field-updatable anchors; non-updatable anchors can be reached only through procurement, timestamping and retirement. The measurements also bound what migration can achieve. Past transitions took three to nine years after the decision and fourteen after the replacement standard, and each left a few percent of verifiers behind, a third where devices could not update their trust stores. A full census should measure that residual per anchor, record post-quantum migration times as they are observed, and add anchor classes with longer device and artifact lives.

Although the motivation here is the quantum transition, nothing in the distinction between adoption and removal is specific to it. Whenever verification material stays accepted after the assumption behind it has failed, whether a hash function is broken, a CA is compromised, or a signing key is revoked on devices that never learn of it, the same residual window opens and the same stages and measurements apply.

\section*{Data and code availability}

The coding protocol, the 30-row coding sheet with per-anchor rationales and sources, the validator, and the analysis code (Python standard library only) are included with this submission as ancillary files (directory \texttt{anc/}), with a README describing how to reproduce the results.
Running \texttt{analyze.py} on the coding sheet regenerates the numbers in every census table (exposure, strata, Mosca gap, observability, target priority and the sensitivity analyses), as a Markdown summary, CSV files and SVG figures; the PDF figures in the paper are converted from those SVGs. Some historical inputs, such as the two Android readings and the KSK residual readings, are constants in the script, sourced in the text. Tables~\ref{tab:ymeasured}, \ref{tab:addremove} and~\ref{tab:residual} report published measurements with their sources; the migration ranges they support are recorded per anchor in the sheet.

The second coders' sheets and notes, and the comparisons with the first coding, are in the folders \texttt{second\_coder} (GLM-5.3) and \texttt{second\_coder\_round2} (DeepSeek V4.1 Flash, with the codebook it was given and its session log) of the ancillary files.

\section*{Use of AI tools}

The author designed the study, developed the exposure model and analysis code, coded the anchors, made the paper's two central arguments and wrote the first draft. Claude (Anthropic) was used to extend and revise the model and analysis, compile published measurements, propose the artifact shelf-life ranges, draft and revise parts of the text, and check references. GLM-5.3 (Z.ai) and DeepSeek V4.1 Flash made the two second codings described in Section~\ref{sec:limits}. The author reviewed all changes and takes full responsibility for the content.

\bibliographystyle{plainnat}
\bibliography{refs}

\begin{thebibliography}{98}
\providecommand{\natexlab}[1]{#1}
\providecommand{\url}[1]{\texttt{#1}}
\expandafter\ifx\csname urlstyle\endcsname\relax
  \providecommand{\doi}[1]{doi: #1}\else
  \providecommand{\doi}{doi: \begingroup \urlstyle{rm}\Url}\fi

\bibitem[Aaronson(2026)]{aaronson2026}
Scott Aaronson.
\newblock Will you heed my warnings {NOW}?
\newblock Shtetl-Optimized, \url{https://scottaaronson.blog/?p=9718}, 2026.
\newblock 29 April 2026.

\bibitem[Aas(2016)]{letsencrypt2016}
Josh Aas.
\newblock {Let's Encrypt} root to be trusted by {Mozilla}.
\newblock
  \url{https://letsencrypt.org/2016/08/05/le-root-to-be-trusted-by-mozilla.html},
  August 2016.

\bibitem[Aas(2018)]{letsencrypt2018}
Josh Aas.
\newblock {Let's Encrypt} root trusted by all major root programs.
\newblock
  \url{https://letsencrypt.org/2018/08/06/trusted-by-all-major-root-programs.html},
  August 2018.

\bibitem[Aas and Gable(2020)]{letsencrypt2020}
Josh Aas and Aaron Gable.
\newblock Extending {Android} device compatibility for {Let's Encrypt}
  certificates.
\newblock
  \url{https://letsencrypt.org/2020/12/21/extending-android-compatibility.html},
  December 2020.

\bibitem[Adams et~al.(2001)Adams, Cain, Pinkas, and Zuccherato]{rfc3161}
Carlisle Adams, Pat Cain, Denis Pinkas, and Robert Zuccherato.
\newblock Internet {X.509} public key infrastructure time-stamp protocol
  ({TSP}).
\newblock RFC 3161, 2001.

\bibitem[Adkins and Schmieg(2026)]{google2026pqc}
Heather Adkins and Sophie Schmieg.
\newblock Quantum frontiers may be closer than they appear.
\newblock Google blog,
  \url{https://blog.google/innovation-and-ai/technology/safety-security/cryptography-migration-timeline/},
  2026.
\newblock 25 March 2026.

\bibitem[Alam(2026)]{alam2026}
Saeed Alam.
\newblock Quantum-ready secure {WAN}: A risk assessment and migration
  framework.
\newblock arXiv:2609.26225, 2026.

\bibitem[{Android Open Source Project}(2026{\natexlab{a}})]{android_conscrypt}
{Android Open Source Project}.
\newblock Conscrypt.
\newblock
  \url{https://source.android.com/docs/core/ota/modular-system/conscrypt},
  2026{\natexlab{a}}.
\newblock Accessed 10 November 2026.

\bibitem[{Android Open Source Project}(2026{\natexlab{b}})]{aosp_avbtool}
{Android Open Source Project}.
\newblock avbtool.py: Command-line tool for working with {Android} verified
  boot images.
\newblock
  \url{https://android.googlesource.com/platform/external/avb/+/master/avbtool.py},
  2026{\natexlab{b}}.
\newblock Accessed 11 November 2026.

\bibitem[Babbush et~al.(2026)Babbush, Zalcman, Gidney, Broughton, Khattar,
  Neven, Bergamaschi, Drake, and Boneh]{google2026ecc}
Ryan Babbush, Adam Zalcman, Craig Gidney, Michael Broughton, Tanuj Khattar,
  Hartmut Neven, Thiago Bergamaschi, Justin Drake, and Dan Boneh.
\newblock Securing elliptic curve cryptocurrencies against quantum
  vulnerabilities: Resource estimates and mitigations.
\newblock arXiv:2603.28846, March 2026.

\bibitem[Baradziej(2026)]{baradziej2026}
S.~Baradziej.
\newblock Mosca's inequality revisited: a systematic review of quantum
  risk-timing models after the 2025--2026 reductions in quantum resource
  estimates.
\newblock \emph{Frontiers in Computer Science}, 8, 2026.
\newblock \doi{10.3389/fcomp.2026.1914634}.

\bibitem[Benjamin and DeBlasio(2026)]{chromium_pqauth2026}
David Benjamin and Joe DeBlasio.
\newblock Post-quantum {HTTPS} authentication roadmap.
\newblock The Chromium Projects,
  \url{https://www.chromium.org/Home/chromium-security/post-quantum-auth-roadmap/},
  February 2026.

\bibitem[Braun et~al.(2017)Braun, Buchmann, Demirel, Geihs, Fujiwara, Moriai,
  Sasaki, and Waseda]{lincos2017}
Johannes Braun, Johannes Buchmann, Denise Demirel, Matthias Geihs, Mikio
  Fujiwara, Shiho Moriai, Masahide Sasaki, and Atsushi Waseda.
\newblock {LINCOS}: A storage system providing long-term integrity,
  authenticity, and confidentiality.
\newblock In \emph{Proceedings of the 2017 {ACM} Asia Conference on Computer
  and Communications Security}, pages 461--468, 2017.
\newblock \doi{10.1145/3052973.3053043}.

\bibitem[{CA/Browser Forum}(2014)]{cabf_ballot118}
{CA/Browser Forum}.
\newblock Ballot 118 -- {SHA-1} sunset (passed).
\newblock
  \url{https://cabforum.org/2014/10/16/ballot-118-sha-1-sunset-passed/},
  October 2014.

\bibitem[Cooper et~al.(2020)Cooper, Apon, Dang, Davidson, Dworkin, and
  Miller]{sp800208}
David Cooper, Daniel Apon, Quynh Dang, Michael Davidson, Morris Dworkin, and
  Carl Miller.
\newblock Recommendation for stateful hash-based signature schemes.
\newblock NIST Special Publication 800-208, National Institute of Standards and
  Technology, October 2020.

\bibitem[{curl project}(2026)]{mozilla_bundle}
{curl project}.
\newblock {CA} certificates extracted from {Mozilla}.
\newblock \url{https://curl.se/docs/caextract.html}, 2026.

\bibitem[{Dell Technologies}(2021)]{dell_poweredge2021}
{Dell Technologies}.
\newblock Cyber resilient security in {Dell EMC PowerEdge} servers.
\newblock White paper,
  \url{https://dl.dell.com/manuals/common/dell-emc-poweredge-cyber-resilient-security.pdf},
  March 2021.

\bibitem[{Dell Technologies}(2026)]{dell_sbfaq}
{Dell Technologies}.
\newblock Secure boot transition {FAQ}.
\newblock Dell Knowledge Base 000390990,
  \url{https://www.dell.com/support/kbdoc/en-us/000390990/secure-boot-transition-faq},
  2026.
\newblock Accessed 30 November 2026.

\bibitem[{DigiCert}(2026)]{digicert_rootstrategy}
{DigiCert}.
\newblock {DigiCert} root strategy: Aligning with industry standards.
\newblock DigiCert Knowledge Base,
  \url{https://knowledge.digicert.com/alerts/digicert-root-strategy-aligning-with-industry-standards},
  2026.
\newblock Accessed 30 November 2026.

\bibitem[D'Onghia and Lioy(2025)]{donghia2025}
Grazia D'Onghia and Antonio Lioy.
\newblock Towards quantum-resistant trusted computing: Architectures for
  post-quantum integrity verification techniques.
\newblock In \emph{{IEEE} Symposium on Computers and Communications ({ISCC})},
  2025.
\newblock \doi{10.1109/ISCC65549.2025.11326490}.
\newblock arXiv:2601.11095.

\bibitem[{Entrust}(2026)]{entrust2026}
{Entrust}.
\newblock How to migrate your platform for post-quantum cryptography.
\newblock
  \url{https://www.entrust.com/blog/2026/08/migrating-for-post-quantum-cryptography},
  August 2026.

\bibitem[{Executive Office of the President}(2026)]{eo14412}
{Executive Office of the President}.
\newblock Executive order 14412: Securing the nation against advanced
  cryptographic attacks.
\newblock 91 Fed. Reg. 38483, June 2026.

\bibitem[Exelbierd(2026)]{exelbierd2026}
Brian Exelbierd.
\newblock Secure boot certificate expiration is here.
\newblock LWN.net, \url{https://lwn.net/Articles/1079808/}, July 2026.

\bibitem[Fillinger and Stevens(2015)]{fillinger2015}
Max Fillinger and Marc Stevens.
\newblock Reverse-engineering of the cryptanalytic attack used in the {Flame}
  super-malware.
\newblock In \emph{Advances in Cryptology -- {ASIACRYPT} 2015, Part {II}},
  volume 9453 of \emph{Lecture Notes in Computer Science}, pages 586--611.
  Springer, 2015.
\newblock \doi{10.1007/978-3-662-48800-3_24}.

\bibitem[Gidney(2025)]{gidney2025}
Craig Gidney.
\newblock How to factor 2048 bit {RSA} integers with less than a million noisy
  qubits.
\newblock arXiv:2505.15917 [quant-ph], 2025.

\bibitem[Goldberg and Voci(2026)]{cloudflare2026eo}
Sharon Goldberg and Vincent Voci.
\newblock The {White House}'s post-quantum executive order is an important
  milestone. {It's} time to get to work.
\newblock Cloudflare blog,
  \url{https://blog.cloudflare.com/post-quantum-eo-2026}, 2026.

\bibitem[Gondrom et~al.(2007)Gondrom, Brandner, and Pordesch]{rfc4998}
Tobias Gondrom, Ralf Brandner, and Ulrich Pordesch.
\newblock Evidence record syntax ({ERS}).
\newblock RFC 4998, 2007.

\bibitem[Haber and Stornetta(1991)]{haber1991}
Stuart Haber and W.~Scott Stornetta.
\newblock How to time-stamp a digital document.
\newblock \emph{Journal of Cryptology}, 3\penalty0 (2):\penalty0 99--111, 1991.

\bibitem[Hoffman-Andrews(2020)]{letsencrypt2020own}
Jacob Hoffman-Andrews.
\newblock Standing on our own two feet.
\newblock \url{https://letsencrypt.org/2020/11/06/own-two-feet.html}, November
  2020.

\bibitem[{HP}(2026)]{hp_qrc}
{HP}.
\newblock {HP} quantum-resistant cryptography.
\newblock
  \url{https://discover.hp.com/dhhs/items/hp-quantum-resistant-cryptography-9213},
  2026.
\newblock Accessed 11 November 2026.

\bibitem[{HP Inc.}(2024)]{hp_esc_fips}
{HP Inc.}
\newblock {HP} endpoint security controller cryptographic library: {FIPS} 140-3
  non-proprietary security policy.
\newblock
  \url{https://csrc.nist.gov/CSRC/media/projects/cryptographic-module-validation-program/documents/security-policies/140sp4814.pdf},
  2024.

\bibitem[Huston(2018)]{huston2018ksk}
Geoff Huston.
\newblock Analyzing the {KSK} roll.
\newblock APNIC Blog,
  \url{https://blog.apnic.net/2018/10/31/analyzing-the-ksk-roll/}, October
  2018.

\bibitem[Huston(2026{\natexlab{a}})]{huston2026ksk}
Geoff Huston.
\newblock Rolling the root key.
\newblock APNIC Blog,
  \url{https://blog.apnic.net/2026/10/09/rolling-the-root-key-2/}, October
  2026{\natexlab{a}}.

\bibitem[Huston(2026{\natexlab{b}})]{huston2026kskafter}
Geoff Huston.
\newblock Rolling the root key: What happened?
\newblock APNIC Blog,
  \url{https://blog.apnic.net/2026/10/21/rolling-the-root-key-what-happened/},
  October 2026{\natexlab{b}}.

\bibitem[Huston(2026{\natexlab{c}})]{huston2026may}
Geoff Huston.
\newblock Rolling the root key.
\newblock APNIC Blog,
  \url{https://blog.apnic.net/2026/05/05/rolling-the-root-key/}, May
  2026{\natexlab{c}}.

\bibitem[{IANA}(2026{\natexlab{a}})]{iana_anchors}
{IANA}.
\newblock {DNSSEC} trust anchors for the root zone.
\newblock \url{https://data.iana.org/root-anchors/root-anchors.xml},
  2026{\natexlab{a}}.

\bibitem[{IANA}(2026{\natexlab{b}})]{iana_ceremonies}
{IANA}.
\newblock Root {KSK} ceremonies.
\newblock \url{https://www.iana.org/dnssec/ceremonies}, 2026{\natexlab{b}}.
\newblock Ceremony 27 (27 October 2016) generated KSK-2017; ceremony 53, day 2
  (26 April 2024), generated KSK-2024; accessed 4 December 2026.

\bibitem[{IANA}(2026{\natexlab{c}})]{iana_rollover}
{IANA}.
\newblock Trust anchors and rollovers.
\newblock \url{https://www.iana.org/dnssec/files}, 2026{\natexlab{c}}.
\newblock Rollover schedule for KSK-2024 and revocation of KSK-2017; accessed 4
  December 2026.

\bibitem[{ICANN}(2026)]{icann_ksk2026}
{ICANN}.
\newblock {ICANN} reports root zone {KSK} rollover completed as planned.
\newblock
  \url{https://www.icann.org/en/announcements/details/icann-reports-root-zone-ksk-rollover-completed-as-planned-15-10-2026-en},
  October 2026.

\bibitem[{ICANN Office of the CTO}(2019)]{icann_ksk2019}
{ICANN Office of the CTO}.
\newblock Review of the 2018 {DNSSEC} {KSK} rollover.
\newblock Technical report, ICANN, March 2019.

\bibitem[Ivezic(2018)]{ivezic_stft}
Marin Ivezic.
\newblock Sign today, forge tomorrow ({STFT}) or trust now, forge later
  ({TNFL}) risk.
\newblock
  \url{https://postquantum.com/post-quantum/sign-today-forge-sftf-tnfl/},
  October 2018.
\newblock Updated September 2025.

\bibitem[Ivezic(2026{\natexlab{a}})]{ivezic_sigfirst}
Marin Ivezic.
\newblock {PQC} signature migration before encryption: Why trust infrastructure
  comes first.
\newblock
  \url{https://postquantum.com/post-quantum/signature-migration-before-encryption/},
  2026{\natexlab{a}}.

\bibitem[Ivezic(2026{\natexlab{b}})]{ivezic_sigsupply}
Marin Ivezic.
\newblock The signature supply chain: How deep does digital trust go?
\newblock \url{https://postquantum.com/post-quantum/signature-supply-chain/},
  2026{\natexlab{b}}.
\newblock 23 April 2026.

\bibitem[Jones(2017)]{mozilla_sha1_2017}
J.C. Jones.
\newblock The end of {SHA-1} on the public web.
\newblock Mozilla Security Blog,
  \url{https://blog.mozilla.org/security/2017/02/23/the-end-of-sha-1-on-the-public-web/},
  February 2017.

\bibitem[Kaliski(2026)]{kaliski2026vuln}
Burt Kaliski.
\newblock Vulnerability windows and exposure costs: Modeling the effects of
  stale trust.
\newblock Verisign Blog,
  \url{https://blog.verisign.com/security/vulnerability-windows/}, October
  2026.

\bibitem[Kampanakis and Sikeridis(2019)]{kampanakis2019}
Panos Kampanakis and Dimitrios Sikeridis.
\newblock Two {PQ} signature use-cases: Non-issues, challenges and potential
  solutions.
\newblock Cryptology {ePrint} Archive, Paper 2019/1276,
  \url{https://eprint.iacr.org/2019/1276}, 2019.

\bibitem[Karagiannis(2025)]{karagiannis_pqshield}
Konstantinos Karagiannis.
\newblock The hidden threat: Harvest-now-forge-later and the collapse of
  digital trust.
\newblock \emph{Shielded: The Last Line of Cyber Defense} podcast, PQShield,
  \url{https://pqshield.com/publications/the-hidden-threat-harvest-now-forge-later-and-the-collapse-of-digital-trust/},
  December 2025.
\newblock Episode released 4 December 2025.

\bibitem[Kovacs(2024)]{hp2024esc}
Eduard Kovacs.
\newblock Quantum attack protection added to {HP} business {PCs}.
\newblock
  \url{https://www.securityweek.com/quantum-attack-protection-added-to-hp-business-pcs/},
  March 2024.

\bibitem[Laurie et~al.(2013)Laurie, Langley, and Kasper]{rfc6962}
Ben Laurie, Adam Langley, and Emilia Kasper.
\newblock Certificate transparency.
\newblock RFC 6962, June 2013.

\bibitem[{Let's Encrypt}(2020)]{letsencrypt2020x2}
{Let's Encrypt}.
\newblock {Let's Encrypt}'s new root and intermediate certificates.
\newblock
  \url{https://letsencrypt.org/2020/09/17/new-root-and-intermediates.html},
  September 2020.

\bibitem[{Let's Encrypt}(2023)]{letsencrypt2023}
{Let's Encrypt}.
\newblock Shortening the {Let's Encrypt} chain of trust.
\newblock \url{https://letsencrypt.org/2023/07/10/cross-sign-expiration.html},
  July 2023.

\bibitem[{Let's Encrypt}(2024)]{letsencrypt2024}
{Let's Encrypt}.
\newblock New intermediate certificates.
\newblock
  \url{https://letsencrypt.org/2024/03/19/new-intermediate-certificates.html},
  March 2024.

\bibitem[{Let's Encrypt}(2025)]{letsencrypt_compat}
{Let's Encrypt}.
\newblock Certificate compatibility.
\newblock \url{https://letsencrypt.org/docs/certificate-compatibility/}, 2025.
\newblock Last updated 19 January 2025; accessed 10 November 2026.

\bibitem[Levin(2019)]{levin_iboot}
Jonathan Levin.
\newblock {iBoot}.
\newblock \url{https://newosxbook.com/bonus/iBoot.pdf}, 2019.
\newblock Companion material to the *{OS} Internals books; certificate parsed
  with openssl from a dumped A12 SecureROM; accessed 11 November 2026.

\bibitem[{Microsoft}(2013)]{ms_adv2880823}
{Microsoft}.
\newblock Deprecation of {SHA-1} hashing algorithm for {Microsoft} root
  certificate program.
\newblock Microsoft Security Advisory 2880823, November 2013.

\bibitem[{Microsoft}(2019)]{ms_kb4472027}
{Microsoft}.
\newblock 2019 {SHA-2} code signing support requirement for {Windows} and
  {WSUS}.
\newblock Microsoft Support, KB4472027, 2019.
\newblock Updated 2020.

\bibitem[{Microsoft}(2024)]{ms_kb5036210}
{Microsoft}.
\newblock Deploying {Windows UEFI CA 2023} certificate to {Secure Boot} allowed
  signature database ({DB}).
\newblock Microsoft Support, KB5036210, February 2024.
\newblock The KB number now redirects to KB5062710.

\bibitem[{Microsoft}(2025{\natexlab{a}})]{ms_cve202324932}
{Microsoft}.
\newblock Enterprise deployment guidance for {CVE-2023-24932}.
\newblock Microsoft Support, KB5053946, February 2025{\natexlab{a}}.

\bibitem[{Microsoft}(2025{\natexlab{b}})]{ms_kb5062710}
{Microsoft}.
\newblock {Windows} {Secure Boot} certificate expiration and {CA} updates.
\newblock Microsoft Support, KB5062710, 2025{\natexlab{b}}.

\bibitem[{Microsoft}(2026{\natexlab{a}})]{ms_kb5079373}
{Microsoft}.
\newblock When {Secure Boot} certificates expire on {Windows} devices.
\newblock Microsoft Support, KB5079373, 2026{\natexlab{a}}.

\bibitem[{Microsoft}(2026{\natexlab{b}})]{ms_pqcsb2026}
{Microsoft}.
\newblock {PQC} {UEFI} {Secure Boot} requirements for {Windows} devices.
\newblock Microsoft Learn,
  \url{https://learn.microsoft.com/en-us/windows-hardware/manufacture/desktop/pqc-uefi-secure-boot-requirements-windows-devices},
  2026{\natexlab{b}}.
\newblock Updated 24 November 2026; accessed 30 November 2026.

\bibitem[{Microsoft}(2026{\natexlab{c}})]{ms_secureboot_objects}
{Microsoft}.
\newblock secureboot\_objects.
\newblock \url{https://github.com/microsoft/secureboot_objects},
  2026{\natexlab{c}}.

\bibitem[{Microsoft Digital}(2026)]{ms_insidetrack2026}
{Microsoft Digital}.
\newblock Keeping the enterprise secure by default: {Secure Boot} certificate
  updates at {Microsoft}.
\newblock Microsoft Inside Track,
  \url{https://www.microsoft.com/insidetrack/blog/keeping-the-enterprise-secure-by-default-secure-boot-certificate-updates-at-microsoft/},
  August 2026.

\bibitem[Moody et~al.(2026)Moody, Perlner, Regenscheid, Robinson, and
  Cooper]{nistir8547}
Dustin Moody, Ray Perlner, Andrew Regenscheid, Angela Robinson, and David
  Cooper.
\newblock Transition to post-quantum cryptography standards.
\newblock NIST Internal Report 8547, National Institute of Standards and
  Technology, October 2026.

\bibitem[Mosca(2015)]{mosca2018}
Michele Mosca.
\newblock Cybersecurity in an era with quantum computers: will we be ready?
\newblock Cryptology {ePrint} Archive, Paper 2015/1075, 2015.
\newblock URL \url{https://eprint.iacr.org/2015/1075}.

\bibitem[Mosca and Piani(2026)]{moscapiani2025}
Michele Mosca and Marco Piani.
\newblock Quantum threat timeline report 2025.
\newblock Technical report, Global Risk Institute and evolutionQ, March 2026.

\bibitem[{Mozilla}(2026)]{mozilla_rootlifecycle}
{Mozilla}.
\newblock {CA}/root {CA} lifecycles.
\newblock Mozilla Wiki, \url{https://wiki.mozilla.org/CA/Root_CA_Lifecycles},
  2026.
\newblock Accessed 11 November 2026.

\bibitem[{National Institute of Standards and Technology}(2002)]{fips180_2}
{National Institute of Standards and Technology}.
\newblock Secure hash standard.
\newblock Federal Information Processing Standards Publication 180-2, NIST,
  August 2002.

\bibitem[{National Institute of Standards and
  Technology}(2024{\natexlab{a}})]{fips204}
{National Institute of Standards and Technology}.
\newblock Module-lattice-based digital signature standard.
\newblock FIPS 204, NIST, 2024{\natexlab{a}}.

\bibitem[{National Institute of Standards and
  Technology}(2024{\natexlab{b}})]{fips205}
{National Institute of Standards and Technology}.
\newblock Stateless hash-based digital signature standard.
\newblock FIPS 205, NIST, 2024{\natexlab{b}}.

\bibitem[{National Security Agency}(2022)]{cnsa2}
{National Security Agency}.
\newblock Announcing the commercial national security algorithm suite 2.0.
\newblock Cybersecurity Advisory, September 2022.

\bibitem[{National Security Agency}(2026{\natexlab{a}})]{nsa_pp264956}
{National Security Agency}.
\newblock Immediate actions to push toward post-quantum.
\newblock Cybersecurity Advisory PP-26-4956, Version 1.0,
  \url{https://media.defense.gov/2026/Dec/01/2004039413/-1/-1/0/CSA_Immediate_Actions_Push_Toward_PQC.PDF},
  December 2026{\natexlab{a}}.

\bibitem[{National Security Agency}(2026{\natexlab{b}})]{nsa_pr2026}
{National Security Agency}.
\newblock {NSA} advises immediate transition to post-quantum cryptography to
  protect national security systems.
\newblock Press release,
  \url{https://www.nsa.gov/Press-Room/Press-Releases-Statements/Press-Release-View/Article/4662430/nsa-advises-immediate-transition-to-post-quantum-cryptography-to-protect-nation/},
  December 2026{\natexlab{b}}.

\bibitem[Newman et~al.(2022)Newman, Meyers, and Torres-Arias]{sigstore2022}
Zachary Newman, John~Speed Meyers, and Santiago Torres-Arias.
\newblock Sigstore: Software signing for everybody.
\newblock In \emph{Proceedings of the 2022 {ACM} {SIGSAC} Conference on
  Computer and Communications Security ({CCS})}, 2022.

\bibitem[O'Brien et~al.(2017)O'Brien, Sleevi, and Whalley]{chrome_symantec2017}
Devon O'Brien, Ryan Sleevi, and Andrew Whalley.
\newblock Chrome's plan to distrust {Symantec} certificates.
\newblock Google Security Blog,
  \url{https://security.googleblog.com/2017/09/chromes-plan-to-distrust-symantec.html},
  September 2017.

\bibitem[{Office of Management and Budget}(2026)]{omb_m2615}
{Office of Management and Budget}.
\newblock Execution of the migration to post-quantum cryptography.
\newblock Memorandum M-26-15, June 2026.

\bibitem[Ogbuanya(2024{\natexlab{a}})]{ms_revoke2024}
Sochi Ogbuanya.
\newblock Revoking vulnerable {Windows} boot managers.
\newblock Windows IT Pro Blog,
  \url{https://techcommunity.microsoft.com/blog/windows-itpro-blog/revoking-vulnerable-windows-boot-managers/4121735},
  2024{\natexlab{a}}.

\bibitem[Ogbuanya(2024{\natexlab{b}})]{ms_sbkeys2024}
Sochi Ogbuanya.
\newblock Updating {Microsoft} {Secure Boot} keys.
\newblock Windows IT Pro Blog,
  \url{https://techcommunity.microsoft.com/blog/windows-itpro-blog/updating-microsoft-secure-boot-keys/4055324},
  2024{\natexlab{b}}.

\bibitem[Osterweil(2026)]{osterweil2026exposure}
Eric Osterweil.
\newblock Security is priceless, but exposure costs must be quantified.
\newblock Verisign Labs Technical Report,
  \url{https://www.verisigninformed.com/_assets/documents/security-is-priceless.pdf},
  2026.

\bibitem[Ounsworth(2025)]{ounsworth2025}
Mike Ounsworth.
\newblock Re: Post-quantum cryptography: slide deck released under {CC}
  license.
\newblock NIST pqc-forum mailing list,
  \url{https://groups.google.com/a/list.nist.gov/g/pqc-forum/c/dhVMKBhMy0g},
  July 2025.
\newblock Message of 15 July 2025.

\bibitem[{Principled Technologies}(2026)]{pt2026pc}
{Principled Technologies}.
\newblock Security features in {Dell}, {HP}, and {Lenovo} {PC} systems: A
  research-based comparison.
\newblock Report commissioned by Dell Technologies,
  \url{https://www.principledtechnologies.com/Dell/Dell-intel-security-features-0726.pdf},
  July 2026.

\bibitem[Reddy.K et~al.(2025)Reddy.K, Wing, and Rosomakho]{reddy_pqsigmig}
Tirumaleswar Reddy.K, Dan Wing, and Yaroslav Rosomakho.
\newblock Guidance for migration to composite, dual, or {PQC} authentication.
\newblock IETF Internet-Draft draft-reddy-pquip-pqc-signature-migration-01,
  October 2025.
\newblock Work in progress.

\bibitem[Rosomakho and Sullivan(2026)]{iab_prague2026}
Yaroslav Rosomakho and Nick Sullivan.
\newblock Post-quantum authentication: Lessons from {Prague}.
\newblock IETF Blog,
  \url{https://www.ietf.org/blog/iab-pq-workshop-impressions/}, November 2026.
\newblock Summary of the IAB Workshop on Accelerating the Deployment of
  Post-Quantum Authentication, Prague, 11--12 October 2026.

\bibitem[{Sectigo}(2024)]{sectigo_rootlifecycle}
{Sectigo}.
\newblock Enhancements to root {CA} and hierarchies.
\newblock
  \url{https://www.sectigo.com/resource-library/enhancements-to-root-ca-and-hierarchies},
  January 2024.
\newblock Accessed 11 November 2026.

\bibitem[Sheffer and Reddy.K(2026)]{sheffer_pqcontinuity}
Yaron Sheffer and Tirumaleswar Reddy.K.
\newblock {PQC} continuity: Downgrade protection for {TLS} servers migrating to
  {PQC}.
\newblock IETF Internet-Draft draft-sheffer-tls-pqc-continuity-02, June 2026.
\newblock Work in progress.

\bibitem[Shor(1997)]{shor1997}
Peter~W. Shor.
\newblock Polynomial-time algorithms for prime factorization and discrete
  logarithms on a quantum computer.
\newblock \emph{SIAM Journal on Computing}, 26\penalty0 (5):\penalty0
  1484--1509, 1997.

\bibitem[Sikeridis et~al.(2020)Sikeridis, Kampanakis, and
  Devetsikiotis]{sikeridis2020}
Dimitrios Sikeridis, Panos Kampanakis, and Michael Devetsikiotis.
\newblock Post-quantum authentication in {TLS} 1.3: A performance study.
\newblock In \emph{Network and Distributed System Security Symposium ({NDSS})},
  2020.
\newblock \doi{10.14722/ndss.2020.24203}.

\bibitem[Sleevi(2017)]{chrome_symantec_intent2017}
Ryan Sleevi.
\newblock Intent to deprecate and remove: Trust in existing {Symantec}-issued
  certificates.
\newblock blink-dev mailing list,
  \url{https://groups.google.com/a/chromium.org/g/blink-dev/c/eUAKwjihhBs},
  March 2017.

\bibitem[Smol{\'a}r(2026)]{eset2026}
Martin Smol{\'a}r.
\newblock Forgotten {UEFI} shims undermining {Secure Boot}.
\newblock ESET Research, WeLiveSecurity,
  \url{https://www.welivesecurity.com/en/eset-research/forgotten-uefi-shims-undermining-secure-boot/},
  July 2026.

\bibitem[Stevens et~al.(2009)Stevens, Sotirov, Appelbaum, Lenstra, Molnar,
  Osvik, and de~Weger]{stevens2009}
Marc Stevens, Alexander Sotirov, Jacob Appelbaum, Arjen Lenstra, David Molnar,
  Dag~Arne Osvik, and Benne de~Weger.
\newblock Short chosen-prefix collisions for {MD5} and the creation of a rogue
  {CA} certificate.
\newblock In \emph{Advances in Cryptology -- {CRYPTO} 2009}, volume 5677 of
  \emph{Lecture Notes in Computer Science}, pages 55--69. Springer, 2009.
\newblock \doi{10.1007/978-3-642-03356-8_4}.

\bibitem[{Supermicro}(2026)]{supermicro_secfeat}
{Supermicro}.
\newblock Security features descriptions.
\newblock
  \url{https://www.supermicro.com/en/support/security-features-description},
  2026.
\newblock Accessed 12 November 2026.

\bibitem[{The ChromiumOS Authors}(2021)]{vboot_readme}
{The ChromiumOS Authors}.
\newblock vboot\_reference {README}.
\newblock
  \url{https://android.googlesource.com/platform/external/vboot_reference/+/e33704be/README},
  2021.
\newblock Commit e33704be; accessed 11 November 2026.

\bibitem[{The Linux Kernel Documentation}(2026)]{kernel_nova}
{The Linux Kernel Documentation}.
\newblock {FSP} ({Foundation Security Processor}) and secure boot (nova-core).
\newblock \url{https://www.kernel.org/doc/Documentation/gpu/nova/core/fsp.rst},
  2026.
\newblock Accessed 12 November 2026.

\bibitem[Todd(2016)]{opentimestamps}
Peter Todd.
\newblock {OpenTimestamps}: Scalable, trust-minimized, distributed timestamping
  with {Bitcoin}.
\newblock \url{https://petertodd.org/2016/opentimestamps-announcement},
  September 2016.

\bibitem[Wessels(2025)]{verisign2025ksk}
Duane Wessels.
\newblock The 2024--2026 root zone {KSK} rollover: Initial observations and
  early trends.
\newblock Verisign Blog,
  \url{https://blog.verisign.com/security/2024-2026-root-zone-ksk-rollover-initial-observations/},
  March 2025.

\bibitem[Wessels and Arends(2026)]{verisign2026ksk}
Duane Wessels and Roy Arends.
\newblock The 2024--2026 root zone {KSK} rollover: Updates and observations.
\newblock Verisign Blog,
  \url{https://blog.verisign.com/security/2024-2026-root-zone-ksk-rollover-updates-observations/},
  July 2026.

\bibitem[Whalley(2016)]{chrome_sha1_2016}
Andrew Whalley.
\newblock {SHA-1} certificates in {Chrome}.
\newblock Google Security Blog,
  \url{https://security.googleblog.com/2016/11/sha-1-certificates-in-chrome.html},
  November 2016.

\bibitem[Wilson(2023)]{mozilla_mrsp29}
Ben Wilson.
\newblock Version 2.9 of the {Mozilla} root store policy.
\newblock Mozilla Security Blog,
  \url{https://blog.mozilla.org/security/2023/09/13/version-2-9-of-the-mozilla-root-store-policy/},
  September 2023.

\end{thebibliography}

\appendix
\section{Coded anchors}

All values in years. $R_a$ and $D_a$ are coded only for still-shipping anchors (column \texttt{S\_years} and \texttt{D\_years} in the coding sheet); $L_a$ is not used where $u_a=0$. ``Alg.'' is the anchor's key algorithm; --- marks keys whose algorithm is not public, FW-05's RSA key size (2048 to 8192 bits) is chosen per manufacturer, and FW-02's is 2048 or 3072 bits. $w_a$ is the ordinal verifier weight (global 1, regional 0.5, vendor 0.2, niche 0.05).

\begin{footnotesize}
\setlength{\tabcolsep}{2pt}
\begin{longtable}{@{}l >{\raggedright\arraybackslash}p{0.21\linewidth} l l r r r l l l r l@{}}
\caption{Coded anchors.}\label{tab:anchors}\\
\toprule
ID & Anchor & Alg. & \texttt{notAfter} & $R_a$ & $D_a$ & $X_a$ & Update & $Y_a$ & $L_a$ & $w_a$ & Obs. \\
\midrule
\endfirsthead
\toprule
ID & Anchor & Alg. & \texttt{notAfter} & $R_a$ & $D_a$ & $X_a$ & Update & $Y_a$ & $L_a$ & $w_a$ & Obs. \\
\midrule
\endhead
UEFI-01 & Microsoft Corporation UEFI CA 2011 & RSA-2048 & 2026-06-27 & 3 & 10 & 13 & none & $\infty$ & --- & 1 & public \\
UEFI-02 & Microsoft UEFI CA 2023 & RSA-2048 & 2038-06-13 & 3 & 10 & 13 & none & $\infty$ & --- & 1 & public \\
UEFI-03 & Microsoft Corporation KEK CA 2011 & RSA-2048 & 2026-06-24 & 3 & 10 & 13 & none & $\infty$ & --- & 1 & partial \\
UEFI-04 & Microsoft Corporation KEK 2K CA 2023 & RSA-2048 & 2038-03-02 & 3 & 10 & 13 & none & $\infty$ & --- & 1 & partial \\
UEFI-05 & Microsoft Windows Production PCA 2011 & RSA-2048 & 2026-10-19 & 3 & 10 & 13 & none & $\infty$ & --- & 1 & public \\
UEFI-06 & Windows UEFI CA 2023 & RSA-2048 & 2035-06-13 & 3 & 10 & 13 & none & $\infty$ & --- & 1 & public \\
FW-01 & Dell firmware update signing key & RSA-2048 & --- & 3 & 8 & 11 & none & $\infty$ & --- & 0.2 & partial \\
FW-02 & HP firmware update signing key & RSA & --- & 3 & 8 & 11 & none & $\infty$ & --- & 0.2 & partial \\
FW-03 & Lenovo firmware update signing key & --- & --- & 3 & 8 & 11 & none & $\infty$ & --- & 0.2 & opaque \\
FW-04 & Supermicro BIOS/BMC signing key & RSA-4096 & --- & 3 & 8 & 11 & hardware & $\infty$ & --- & 0.2 & partial \\
FW-05 & Android Verified Boot root key & RSA & --- & 3 & 8 & 11 & hardware & $\infty$ & --- & 0.2 & partial \\
FW-06 & Apple Secure Boot root & RSA-4096 & 2034-12-14 & 0 & 8 & 8 & hardware & $\infty$ & --- & 1 & partial \\
FW-07 & ChromeOS verified boot root key & RSA-8192 & --- & 3 & 9 & 12 & hardware & $\infty$ & --- & 0.2 & partial \\
FW-08 & NVIDIA GPU firmware signing key & RSA-3072 & --- & 3 & 7 & 10 & hardware & $\infty$ & --- & 0.2 & partial \\
ROOT-01 & ISRG Root X1 & RSA-4096 & 2035-06-04 & --- & --- & 8.6 & field & 3--9 & 3--10 & 1 & public \\
ROOT-02 & DigiCert Global Root G2 & RSA-2048 & 2038-01-15 & --- & --- & 11.2 & field & 3--9 & 3--10 & 1 & public \\
ROOT-03 & Sectigo Public Server Auth.\ Root R46 & RSA-4096 & 2046-03-21 & --- & --- & 19.4 & field & 3--9 & 3--10 & 1 & public \\
ROOT-04 & Microsoft RSA Root CA 2017 & RSA-4096 & 2042-07-18 & --- & --- & 15.7 & field & 3--9 & 3--10 & 1 & public \\
ROOT-05 & Apple Root CA - G3 & P-384 & 2039-04-30 & --- & --- & 12.5 & field & 3--9 & 3--10 & 0.5 & public \\
ROOT-06 & Amazon Root CA 1 & RSA-2048 & 2038-01-17 & --- & --- & 11.2 & field & 3--9 & 3--10 & 1 & public \\
CS-01 & DigiCert Trusted Root G4 & RSA-4096 & 2038-01-15 & --- & --- & 11.2 & field & 3--9 & 5--10 & 1 & public \\
CS-02 & Sectigo Public Code Signing Root R46 & RSA-4096 & 2046-03-21 & --- & --- & 19.4 & field & 3--9 & 5--10 & 1 & public \\
CS-03 & Microsoft Code Signing PCA 2011 & RSA-4096 & 2026-07-08 & --- & --- & 9.4 & field & 3--9 & 5--10 & 1 & public \\
CS-04 & GlobalSign Code Signing Root R45 & RSA-4096 & 2045-03-18 & --- & --- & 18.4 & field & 3--9 & 5--10 & 1 & public \\
TSA-01 & Certum Trusted Network CA 2 & RSA-4096 & 2046-10-06 & --- & --- & 19.9 & field & 3--9 & 10--20 & 0.5 & public \\
TSA-02 & Sectigo Public Timestamping Root R46 & RSA-4096 & 2046-03-21 & --- & --- & 19.4 & field & 3--9 & 10--20 & 1 & public \\
TSA-03 & FreeTSA root & RSA-4096 & 2041-03-07 & --- & --- & 14.3 & field & 3--9 & 10--20 & 0.05 & public \\
DNSSEC-01 & IANA root KSK-2017 (key tag 20326) & RSA-2048 & --- & --- & --- & 0.17 & field & 0--0.2 & 0.02--0.06 & 1 & public \\
DNSSEC-02 & IANA root ZSK (current) & RSA-2048 & --- & --- & --- & 0.25 & field & 0.25--0.5 & 0.02--0.04 & 1 & public \\
DNSSEC-03 & IANA root KSK-2024 (key tag 38696) & RSA-2048 & --- & --- & --- & 5 & field & 2.5--5 & 0.02--0.06 & 1 & public \\
\bottomrule
\end{longtable}
\end{footnotesize}

\section{Observability}
\label{sec:obs}

\begin{figure}[htbp]
\centering
\includegraphics[width=0.72\linewidth]{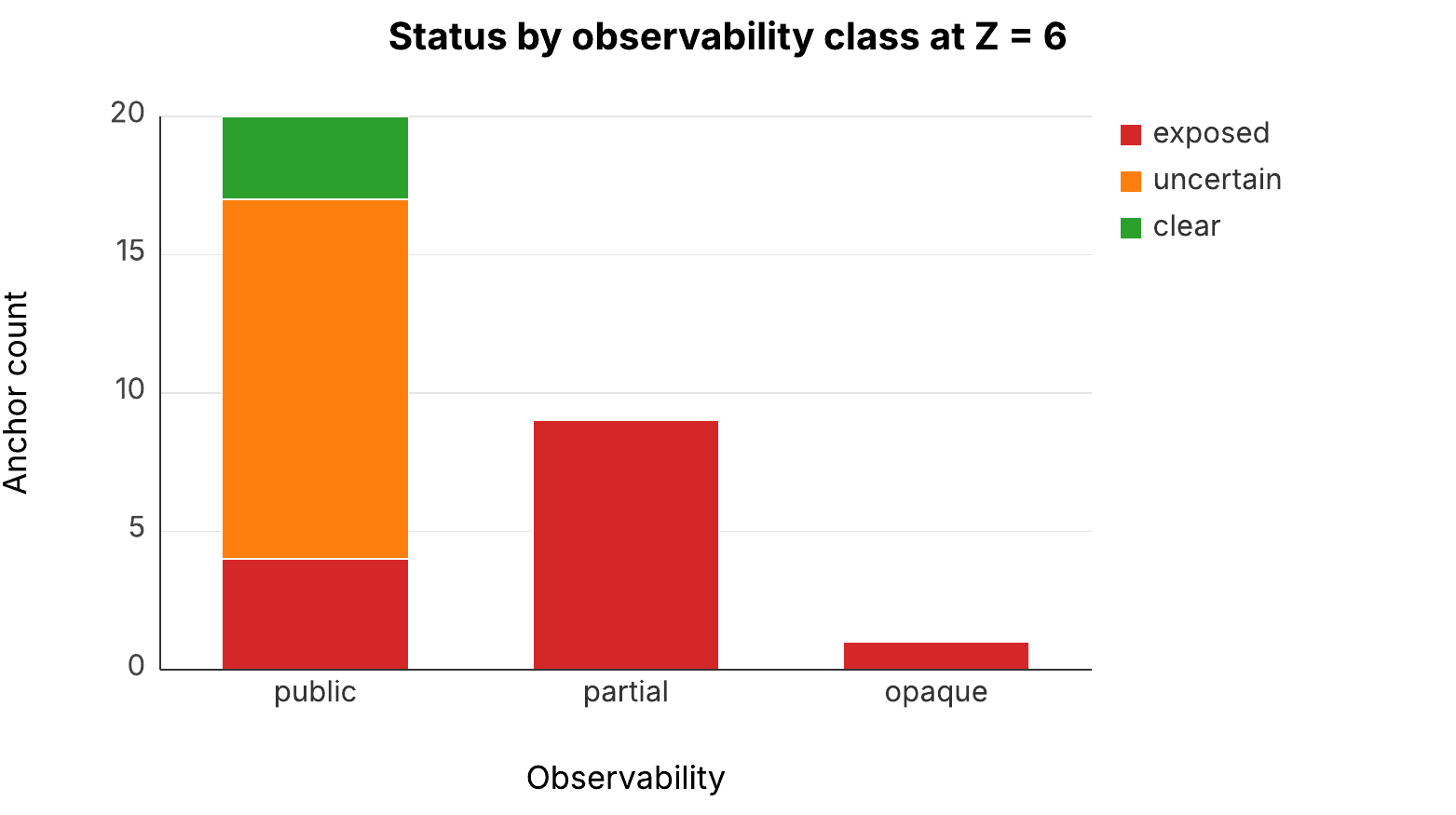}
\caption{Status by observability class at $Z=6$.}
\label{fig:obs}
\end{figure}

One of the fourteen firmware anchors is opaque: no public source was found for the algorithm, key or rotation schedule of Lenovo's firmware-signing key. Nine are documented only partially; for the four other vendor keys, the vendor or a public source documents the signing algorithm and the role of the key, but not the key itself~\cite{dell_poweredge2021,hp_esc_fips,supermicro_secfeat,kernel_nova}. Every anchor in the contrast strata is public. An earlier coding classed all five vendor keys as opaque; the second coding pass (Section~\ref{sec:limits}) found Dell's documented algorithm, and the same check moved four rows to partial. At $Z=6$, 4 of the 20 public anchors are definitely exposed (UEFI-01, UEFI-02, UEFI-05 and UEFI-06), 13 are uncertain and 3 are clear, while all 9 partial anchors and the opaque one are definitely exposed (Table~\ref{tab:obs}, Figure~\ref{fig:obs}).

This gradient restates a coding rule rather than discovering an independent correlation. Opaque and partial anchors are all firmware anchors coded $u_a=0$, and with $u_a=0$ and $X_a>Z$ they are exposed by Proposition~1. What the census does establish is that for none of the fourteen firmware anchors could a public source show a post-quantum update path for devices out of support, and that for ten of them the key or its rotation schedule is not fully public.

\begin{table}[htbp]
\centering
\small
\begin{tabular}{@{}lrrrr@{}}
\toprule
Observability & $n$ & Exposed & Uncertain & Clear \\
\midrule
Public & 20 & 4 & 13 & 3 \\
Partial & 9 & 9 & 0 & 0 \\
Opaque & 1 & 1 & 0 & 0 \\
\bottomrule
\end{tabular}
\caption{Status by observability at $Z=6$.}
\label{tab:obs}
\end{table}

\section{Protocol hypotheses}
\label{sec:hyp}

The four hypotheses below were written in the pilot protocol before the contrast strata were coded. The migration adjustment to the exposure window, the signature Mosca gap and its shelf-life ranges, the shipment window, the measured migration times and non-updating populations, the adoption--removal comparison, the target-priority ranking, and the robustness analyses were introduced afterwards, partly in response to review, and are not pre-registered. Table~\ref{tab:hyp} reports the original hypotheses against the current results.

\begin{table}[htbp]
\centering
\small
\begin{tabular}{@{}l p{0.31\linewidth} p{0.49\linewidth}@{}}
\toprule
& Hypothesis & Outcome \\
\midrule
H1 & Non-updatable anchors have longer $X_a$ than field-updatable anchors. & Not supported. The ranges overlap: firmware 8--13 (including the assumed shipment window), root stores 8.6--19.4. \\
H2 & UEFI/firmware has the largest exposure at 2033 and 2035 (tested at $Z=6$ and $Z=8$, November 2032 and 2034). & Falsified on $W^\circ$. Supported on $W$ and $F$ at $Z=6$ and $Z=8$: only firmware anchors are definitely exposed, but the other strata are uncertain, not clear, and residual populations with $D>Z$ are exposed. \\
H3 & A non-trivial share of firmware anchors is opaque. & Weakly supported: 1 of 14 opaque and 9 partial; none of the 16 contrast anchors is either. Four vendor keys first coded opaque were recoded partial once their documented algorithms were found. Exposure is a consequence of the $u_a=0$ coding rule. \\
H4 & Implied signature start precedes key-establishment start under EO 14412. & Supported for firmware-class migration times except at the low end of the range; not supported for root-store migration times, whose implied start overlaps the key-establishment start (Section~\ref{sec:policy}). \\
\bottomrule
\end{tabular}
\caption{Protocol hypotheses and outcomes.}
\label{tab:hyp}
\end{table}

\end{document}